\documentclass[lettersize,journal]{IEEEtran}
\usepackage[T1]{fontenc}
\usepackage{newtxtext}
\usepackage{xcolor}
\usepackage{mathtools}
\usepackage{epsfig,makeidx,color}
\usepackage{amsmath,amssymb,amsfonts}
\usepackage{graphicx}
\usepackage{booktabs}
\usepackage{cite}
\usepackage{url}
\usepackage{multirow}
\usepackage{enumitem}
\usepackage{bm}
\usepackage{amsthm}
\usepackage[switch,pagewise]{lineno}
\usepackage{hyperref}
\usepackage[caption=false,font=footnotesize]{subfig}
\usepackage{algorithm}
\usepackage{algorithmic}
\usepackage{acronym}
\usepackage{array}
\usepackage{bbm}
\usepackage{lipsum}
\usepackage{mathrsfs}
\usepackage{tikz}

\hypersetup{hidelinks}

\usepackage{geometry}
\graphicspath{ {./images/} }
\def\be{ \begin{equation} }
\def\ee{ \end{equation} }
\def\bea{ \begin{eqnarray} }
\def\eea{ \end{eqnarray} }

\def\b0{{\bf 0}}

\newtheorem{proposition}{Proposition}
\newtheorem{corollary}{Corollary}
\newtheorem{remark}{Remark}
\newtheorem{lemma}{Lemma}               

\acrodef{HO}{handover}
\acrodef{TX}{transmitter}
\acrodef{RX}{receiver}
\acrodef{cHO}{cache-based \ac{HO}}
\acrodef{tHO}{token-based \ac{HO}}
\acrodef{ctHO}{joint cache-token based \ac{HO} framework}
\acrodef{BS}{base station}
\acrodef{UE}{user equipment}
\acrodef{LLM}{large language model}
\acrodef{SNR}{signal-to-noise ratio}
\acrodef{KV}{key-value}
\acrodef{RoPE}{rotary position embedding}
\acrodef{GQA}{grouped-query attention}
\acrodef{TTFT}{time-to-first-token}
\acrodef{TP}{tensor parallelism}

\ifCLASSOPTIONonecolumn
\else

\fi

\newcommand{\ccho}{\textsc{ccHO}}
\newcommand{\cctho}{\textsc{cctHO}}
\newcommand{\ctho}{\textsc{ctHO}}
\newcommand{\cho}{\textsc{cHO}}
\newcommand{\tho}{\textsc{tHO}}
\newcommand{\RR}{\mathbb{R}}

\begin{document}
\title{Compressed KV Cache Migration for Low-Latency Edge LLM Handover}

\author{
   \vspace{0.0cm}
    Seunghun~Lee,~\IEEEmembership{Graduate Student Member,~IEEE},
    Jihong~Park,~\IEEEmembership{Senior~Member,~IEEE},\\
    Ce Zheng,~\IEEEmembership{Member,~IEEE},
    and Hyuncheol~Park,~\IEEEmembership{Life Senior~Member,~IEEE}

    \thanks{
        S. Lee and H. Park are with
        the School of Electrical Engineering,
        Korea Advanced Institute of Science and Technology,
        Daejeon 34141,
        Republic of Korea
        (e-mail: {seunghun21@kaist.ac.kr; hcpark@kaist.ac.kr}).

        J. Park is with
        ISTD Pillar, Singapore University of Technology and Design (SUTD),
        8 Somapah Rd, Singapore 487372, 
        Singapore
        (e-mail: {jihong\_park@sutd.edu.sg}).

        C. Zheng is with the Department of Broadband Communication, 
        Pengcheng Lab,
        Shenzhen 518066, China
        (e-mail: {zhengc@pcl.ac.cn}).
    }
    \thanks{
This work was supported in part by A$^\ast$STAR under its IAF-ICP (H25-MCP3438), in part by the IITP-ITRC grant funded by the Korean government (MSIT) (IITP-2026-RS-2023-00259991), and in part by National Research Foundation of Korea(NRF) grant funded by the Korea government(MSIT)(RS-2026-25470634).
     (\textit{Corresponding author: 
     J. Park})
     }

\vspace{-0.8cm}
}

\maketitle
\begin{abstract}
Edge deployment of large language models (LLMs) at base stations (BSs) enables low-latency token streaming for mobile users, but user mobility triggers service interruptions during inter-BS handover (HO).
To resume generation at the target BS after HO, the key-value (KV) cache
accumulated during prior inference must be recovered, either by
transferring it from the source BS over the backhaul link or by
recomputing it locally via prefill{.} {Cache transfer and local prefill can run concurrently on different parts of the context to accelerate cache recovery. Since not all tokens contribute equally to token generation, handover delay can be further reduced through selective KV cache transfer.}
{{We therefore introduce} importance-aware KV cache compression, in which the source BS selects the entries by its own attention weights. {To quantify the impact of compression, we} define an eviction error as the fraction of attention mass discarded and minimize the handover delay subject to a tolerance on this error. {The resulting optimization problem is solved at the source BS in under 1~ms for each request}{, with a delay within 0.04\% of the optimum}{.} To analyze the optimum, we derive analytical expressions from an approximate model of the eviction error.}
{We evaluate the method on Llama-3.1-8B and Llama-3.1-70B with measured attention scores and delay parameters. For each model, we use the largest tolerance that keeps all five LongBench task categories at 95\% or more of the full-cache quality. With 8{,}192 context tokens and a 50~Gbps backhaul, the handover delay is $3.1\times$ shorter for 8B and $2.4\times$ shorter for 70B than with uncompressed cache-token handover, and $12.9\times$ and $28.7\times$ shorter than with token-based handover.}
\end{abstract}


\ifCLASSOPTIONonecolumn
\baselineskip 28pt
\fi
\section{Introduction}
\label{sec:intro}

\IEEEPARstart{L}{arge} {language model (LLM)}\acused{LLM} inference is increasingly deployed at the network edge to reduce latency for interactive services~\cite{specprefill,ctho}.
Unlike cloud-based \ac{LLM}, edge \ac{LLM} co-locates models with \acp{BS}, enabling sub-second \ac{TTFT} for inference over wireless access links.
{When a \ac{UE} hands over from a source \ac{BS} to a target \ac{BS}, the target \ac{BS} must recover {the inference state maintained at the source \ac{BS}, including the context tokens and their associated \ac{KV} cache, to resume token generation.}}

{The KV cache stores the accumulated key and value projection tensors across all transformer layers for the context tokens.} {For Llama-3.1-8B with a context of {8{,}192} tokens in brain floating point 16-bit (BF16), the KV cache is about 1.1~GB even with \ac{GQA} \cite{gqa}. The KV cache of Llama-3.1-70B is 2.7~GB. The target \ac{BS} can recover the KV cache in two ways. First, it can receive the full KV cache over the backhaul link. This recovers the state exactly but takes a long time when the bandwidth is limited. Second, it can receive the token IDs and recompute the cache by prefill. This needs no cache transfer, but the compute time grows with the context length.}

{Running transfer and prefill at the same time further reduces the handover delay. Our earlier work on cache-token handover (\ctho{})~\cite{ctho} optimizes this split. Among the $n$ context tokens, the target \ac{BS} prefills the first $n-k$ tokens. At the same time, the source \ac{BS} transfers the KV cache of the last $k$ tokens.
Balancing the transfer time and the prefill time in this way reduces the delay.
The \ctho{} framework, however, transfers the KV entries of all $k$ suffix tokens regardless of their contribution to generation quality.}

A separate line of work has shown that not all tokens contribute equally to generation.
Speculative prefill~\cite{specprefill} {uses} this observation by using a lightweight draft model's attention scores to identify important input tokens and selectively feeding them to a larger target model, skipping unimportant positions to accelerate the prefill phase.
{{However, estimating token importance using a different and smaller model may introduce approximation errors.} Attention-based eviction methods~\cite{h2o,snapkv,sagekv} {retain heavy-hitter tokens that receive most of the attention weight and remove the rest, reducing the KV cache by 50\% to 90\% with a small quality loss}~\cite{expected_attn}.
{However, these methods focus on reducing memory usage on a single device without considering cache transfer costs. Both approaches demonstrate that a small fraction of tokens receives most of the attention, motivating the exploitation of token importance for efficient KV cache migration.}}

{This work combines the transfer optimization of \ctho{} with importance-aware token selection {for transfer}. The selection keeps only the KV cache entries of tokens with high attention. The source \ac{BS} and the target \ac{BS} run the same model. The source \ac{BS} therefore already has the exact attention scores from its own inference and can rank the tokens without additional computation.
This combination adds a new variable, the token retention ratio $\alpha$. A smaller $\alpha$ evicts more tokens and reduces the transferred volume and the delay {but also} discards attention mass that the target model uses for generation, which lowers the output quality. Balancing delay and quality therefore requires optimizing $\alpha$ jointly with the cache-token split. Neither \ctho{} nor single-device eviction considers this joint {optimization} problem.}

In \ctho{}, the suffix length $k$ is the only decision variable that affects delay.
However, once compression is introduced, the retention ratio $\alpha$ simultaneously determines both the transfer volume and the generation quality from the KV cache.
{The joint optimization over $(k, \alpha)$ therefore has a quality constraint in addition to the delay objective. A tighter quality requirement leads to a higher delay.}

{We compress the transferred KV cache by attention-based token eviction. The source \ac{BS} scores each suffix token with its own attention weights and discards the entries with low importance.
We define an eviction error $E_{\mathrm{att}}$ as the fraction of attention mass that is discarded. We then minimize the handover delay subject to $E_{\mathrm{att}} \leq \varepsilon$. The source \ac{BS} solves this problem for each request with the importance scores of that request. {The solution meets the error constraint for every request.} To analyze how the optimum depends on the bandwidth, the prefill cost, and the tolerance, we fit an approximate model of $E_{\mathrm{att}}$ to measured attention scores. From this model, we derive analytical expressions of the optimum. {The source \ac{BS} uses the split given by these expressions as the starting point of its search.}}

Our contributions are as follows.
\begin{enumerate}[nosep]
    \item
    We apply importance scoring to the transferred suffix and design a compressed KV cache migration method that retains only the high-importance KV entries while discarding the rest.
    \item
    {We define an eviction error $E_{\mathrm{att}}$ that measures the fraction of attention mass discarded and formulate a {handover delay minimization problem} subject to $E_{\mathrm{att}} \leq \varepsilon$. We solve this problem for each request by a bisection search over the split, which takes less than one millisecond. {Full-cache transfer, full prefill, and their hybrid are special cases of this problem.} To analyze how the optimum depends on the system parameters, we derive analytical expressions from an approximate model of $E_{\mathrm{att}}$. {These expressions also give the starting point of the search.}}
    \item
    {{We evaluate the method on Llama-3.1-8B and Llama-3.1-70B with measured attention scores, answer quality, and delay parameters.} At $n={8{,}192}$ and $C=50$~Gbps, the handover delay is $3.14\times$ shorter for 8B and $2.41\times$ shorter for 70B than that of uncompressed cache-token handover.}
\end{enumerate}

The remainder is organized as follows.
Section~\ref{sec:related} reviews related work.
Section~\ref{sec:system} presents the system model and the proposed attention-based token selection mechanism.
Section~\ref{sec:sctho} formulates the delay-constrained optimization, {presents its solution for each request, and analyzes the optimal retention ratio $\alpha^\star$ and split $k^\star$ with an approximate model.}
Section~\ref{sec:experiments} provides experimental validation and discussion, and
Section~\ref{sec:conclusion} concludes.

\section{Related Work}
\label{sec:related}

\subsection{KV Cache Compression and Transfer}
KV cache eviction methods reduce memory usage by discarding low-importance entries during inference.
H2O~\cite{h2o} tracks accumulated attention scores to identify heavy-hitter tokens.
SnapKV~\cite{snapkv} performs one-time top-$k$ selection using an observation window.
SAGE-KV~\cite{sagekv} extends selection to both token and head granularity.
Expected Attention~\cite{expected_attn} models future query distributions as Gaussian for closed-form importance.
CAOTE~\cite{caote} integrates value vector norms into the criterion.
These methods all target single-device memory optimization and do not consider network transfer costs. {We compare the proposed token selection with H2O, SnapKV, SAGE-KV, and CAOTE in Section~\ref{sec:experiments}.}

Orthogonally, KV cache quantization reduces per-entry precision rather than token count. KIVI~\cite{kivi} provides tuning-free 2-bit asymmetric quantization, KVQuant~\cite{kvquant} scales to 10M-token contexts via per-channel key quantization and non-uniform datatypes, and GEAR~\cite{gear} combines low-rank decomposition with quantization for near-lossless compression.
For network-oriented transfer, CacheGen~\cite{cachegen} encodes KV caches into compact bitstreams via tensor coding {with 3.5 to 4.3$\times$ compression}, LMCache~\cite{lmcache} provides cross-engine KV sharing infrastructure, BanaServe~\cite{banaserve} performs attention-level migration for datacenter load balancing, and IMPRESS~\cite{impress} implements importance-informed multi-tier prefix storage.
All of these works focus on reducing computation or storage
cost and do not consider the
{tradeoff between communication and computation} that arises when recovering
the KV cache at a target \ac{BS} over a capacity-limited
wireless backhaul.

\subsection{Edge LLM Handover and Speculative Methods}
Joint handover and service migration under user mobility have been
studied for general MEC workloads~\cite{Liang21,Guo23,dritsas2026resource},
yet these works migrate coarse computation states such as virtual
machines or cached content rather than the per-layer KV cache that
LLM inference produces.

The \ctho{} framework~\cite{ctho} is, to our knowledge, the first to formulate the edge LLM handover problem, proposing a joint cache-token approach that concurrently prefills a prefix at the target and transfers the suffix cache from the source.
Our work extends this framework {with importance-aware compression of the transferred cache. This compression couples quality and delay, which \ctho{} does not address.}
Separately, speculative decoding~\cite{leviathan2023} uses a draft model to generate candidate tokens verified by the target model in parallel, and speculative prefill~\cite{specprefill} adapts this to the prefill phase by using a draft model's attention to identify important input tokens.

Our approach shares the importance-aware selection principle
with speculative prefill but differs {in setting
and mechanism.}
First, the goal is to reduce transfer volume under limited
backhaul bandwidth rather than to accelerate single-device
compute.
Second, because the source and target \ac{BS} run the identical
model, the source's own attention scores serve as ground-truth
importance rankings without the cross-model approximation error
that a draft-model proxy incurs.
Third, the retained KV cache is transferred from the source
\ac{BS} while the target \ac{BS} prefills the remainder in
parallel, {using the two nodes of the handover} rather
than operating on a single device.

\section{System Model and Proposed Method}
\label{sec:system}

\begin{figure*}[t]
    \centering
    \includegraphics[width=\textwidth]{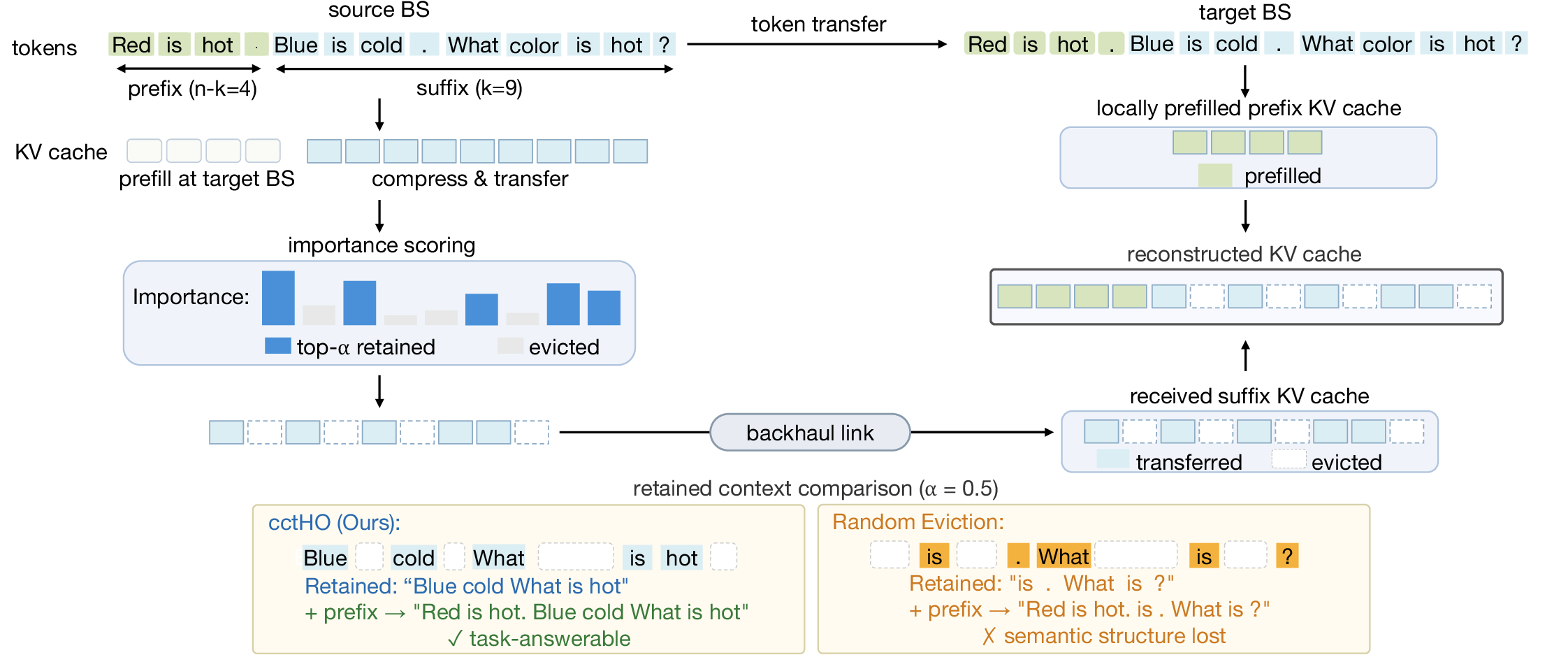}\vspace{-0.3cm}
    \caption{Schematic illustration of the proposed compressed cache-token handover (\cctho{}) framework. The source BS scores each suffix token's importance using its attention weights and transmits KV cache which corresponds to the top-$\lceil \alpha k \rceil$ entries over the backhaul link, while the target BS prefills the prefix KV cache locally in parallel.}
    \label{fig:schematic_illustration}
\end{figure*}

\subsection{Edge LLM Handover Architecture and Delay Model}\label{subsec:architecture}
As shown in Fig.~\ref{fig:schematic_illustration}, we consider intra-operator \ac{HO} between two \acp{BS}, each equipped with an identical LLM with $L$ transformer layers, where each layer {has $H$ \ac{KV} heads under \ac{GQA}} with head dimension $d$.
{We consider a \ac{UE} that is handed over from the source \ac{BS} to the target \ac{BS}.}
At the moment of the handover, the source \ac{BS} has decoded $n$ context tokens, producing a KV cache
\begin{equation}
    \mathcal{C} = \big\{ (\mathbf{K}_\ell, \mathbf{V}_\ell) \in \RR^{H \times n \times d} \times \RR^{H \times n \times d} \big\}_{\ell=1}^{L},
    \label{eq:kv_cache}
\end{equation}
which yields a per-token cache size of  $s = 2 L H d b$ bits across all $L$ layers{, where $b$ is the number of bits per element and equals 16 for BF16}.

Upon handover, the target BS must recover the full KV cache before it can resume token generation.
{Two ways to recover the cache are available. The source BS can transfer the existing cache over the backhaul link, or the target BS can recompute it locally by running prefill on the token IDs.} All token IDs are transmitted to the target BS and the corresponding time is negligible.\footnote{In multi-cell handover scenarios where a UE traverses
BS$_A \!\to\, $BS$_B \!\to\, $BS$_C$, the KV entries evicted
during the BS$_A \!\to\, $BS$_B$ handover are not cached at BS$_B$.
Because all raw token IDs are forwarded at each handover,
the target BS can recover the missing KV entries via prefill
in parallel with post-handover decoding, preventing eviction
errors from accumulating across successive handovers.}
KV cache transfer is limited by backhaul bandwidth, while prefill is limited by compute throughput. {Neither way alone gives the lowest delay for all bandwidths and context lengths.}

We model the handover delay as the time from handover trigger {until the target \ac{BS} holds the recovered KV cache and can decode the first token}.
We consider $M$ \acp{UE} sharing a total backhaul capacity $C_{\mathrm{total}}$~bits/s.
Under equal rate allocation, the per-UE bandwidth is $C_j = C_{\mathrm{total}} / M$.
For a single UE, $C_j$ reduces to $C_{\mathrm{total}}$. We write $C$ when the single-UE case is clear from context.
{Prefilling $m$ tokens at the target \ac{BS} takes
\begin{equation}
    T_p(m) = \begin{cases} t_0 + m/P, & m > 0,\\ 0, & m = 0, \end{cases}
    \label{eq:prefill_time}
\end{equation}
where $P$ is the prefill throughput in tokens/s and $t_0$ is the fixed cost of a prefill call. Both are measured in Section~\ref{sec:experiments}.}
{Prior work models the prefill time as a quadratic function of the number of tokens~\cite{distserve,sarathiserve}. The projection and feed-forward layers take time proportional to the number of tokens, and self-attention takes time proportional to its square. We use the linear model~\eqref{eq:prefill_time} so that the optimum can be written in closed form in Section~\ref{subsec:approx_analysis}. The quadratic term is small for prefixes of moderate length. When a quadratic function is fitted to our measurements, its quadratic term accounts for at most 3\% of the prefill time for prefixes of up to 1{,}024 tokens, and for 16\% to 24\% at 8{,}192 tokens. Algorithm~\ref{alg:exact} in Section~\ref{subsec:P_main} needs only that $T_p$ increases with the number of tokens. Section~\ref{sec:experiments} reports the error of the linear model and its effect on the delay.}

To process transmission and prefill in parallel, the $n$ context tokens are partitioned into a contiguous prefix of length $n - k$ and a suffix of length $k$, where $k \in [0, n]$ is the \emph{suffix length}.
The prefix is recomputed via local prefill at the target, while the suffix \ac{KV} cache is transferred over the backhaul.
{This assignment follows from causal attention in transformers}~\cite{vaswani}. The \ac{KV} cache entry at position $i$ depends on all preceding positions $0, \ldots, i-1$, so only a contiguous prefix starting from position~0 can be correctly recomputed via prefill.
The suffix entries {are} already correctly computed at the source \ac{BS}{{} and} can additionally be compressed because \ac{RoPE}~\cite{llama3} {keeps the position information of each entry as long as the original position indices are kept.}

Since a small fraction of tokens concentrates the majority of attention mass~\cite{h2o,snapkv}, discarding the less important suffix entries can reduce transfer volume with {a small loss of quality}.
We formalize this selection in Section~\ref{sec:attn_selection} and define the \emph{retention ratio} $\alpha \in (0, 1]$ as the fraction of suffix tokens transmitted{. Then} $\lceil \alpha k \rceil$ entries are sent and the remaining {$k - \lceil \alpha k \rceil$} are discarded.
Here $\lceil \cdot \rceil$ denotes the ceiling function, which rounds $\alpha k$ up to the nearest integer. In the analytical treatment we use the continuous relaxation $\alpha k$ for tractability, with the rounding {error} bounded by $O(1/k)$ and negligible for practical suffix lengths.

The prefix prefill and suffix transfer execute concurrently, so the per-UE handover delay is
\begin{equation}
    {D(k, \alpha) = \max\!\left\{ \frac{q\, s}{C_j}, \; T_p(n-k) \right\} + T_{\mathrm{asm}}(n-k, q),}
    \label{eq:delay_general}
\end{equation}
{where $q = \lceil \alpha k \rceil$. The term $T_{\mathrm{asm}}(n-k, q)$ is the time to merge the $q$ received entries with the prefilled cache of $n-k$ tokens, and it is zero when $q = 0$. This time is a few milliseconds in the measurements of Section~\ref{sec:experiments}. The first decode step after handover is common to all schemes and is not included in $D$.
For fixed $\alpha$, the transfer {time $q s / C_j$} increases in $k$ while the prefill {time $T_p(n-k)$} decreases, so $D(k, \alpha)$ {first decreases and then increases} over $0 \le k < n$.
Setting $\alpha < 1$ reduces the delay but can lower the quality. To quantify this trade-off, we define a selection rule and an error measure in the next section.}

\subsection{Attention-Based Token Selection}
\label{sec:attn_selection}

The retention ratio $\alpha < 1$ requires a criterion for deciding which suffix tokens to retain.
{Since the source \ac{BS} and the target \ac{BS} run the same model, the source \ac{BS} has the exact attention scores from its own inference without additional computation}~\cite{specprefill,h2o,snapkv,sagekv}.
{We score each token with its attention weights.} {In causal attention, the weight assigned by query position $i$ to key position $j$ at layer $\ell \in \{1,\ldots,L\}$ and head $h \in \{1,\ldots,H\}$ is $a_{\ell,h,i,j} \in [0,1]$ with $\sum_{j=1}^{i} a_{\ell,h,i,j} = 1$.}
We use the last token{, at $i = n$,} as the query to evaluate importance, because {its attention distribution is the one computed right before the next token is generated.}
For notational brevity, we write $a_{\ell,h,i} \triangleq a_{\ell,h,n,i}${, where $\sum_{i=1}^{n} a_{\ell,h,i} = 1$}.
{We then aggregate these weights into an importance score for each position by taking the maximum over heads and the mean over layers,}
\begin{equation}
    I(i) = \frac{1}{L} \sum_{\ell=1}^{L} \max_{h \in [H]} \, a_{\ell,h,i}, \quad i = 1, \ldots, n{,}
    \label{eq:importance}
\end{equation}
where $[H] = \{1,\ldots,H\}$.

{The maximum over heads keeps the high weights of the few retrieval heads that attend to important tokens. An average over all heads reduces these weights}~\cite{sagekv},\cite{retrievalhead}.
The mean over layers provides a stable aggregate because different layers attend to different aspects of the input~\cite{h2o}, whereas the maximum is {determined} by a single layer.

Given $I(i)$, the source ranks the suffix positions $\{n-k, \ldots, n-1\}$ and transmits only the top-$\lceil \alpha k \rceil$ entries.
The selected index set is
\begin{equation}
    \mathcal{T}_\alpha(k) \subseteq \{n-k, n-k+1, \ldots, n-1\},
    \quad |\mathcal{T}_\alpha(k)| = \lceil \alpha k \rceil,
    \label{eq:Tak}
\end{equation}
with the convention that $\mathcal{T}_\alpha(n) \subseteq [n]$ when the entire context is the candidate pool.

The KV cache entries transferred over the backhaul are
\begin{equation}
    \mathcal{C}_{k,\alpha} = \big\{ (\mathbf{K}_\ell[:, \mathcal{T}_\alpha(k), :], \; \mathbf{V}_\ell[:, \mathcal{T}_\alpha(k), :]) \big\}_{\ell=1}^{L}.
    \label{eq:sparse_cache}
\end{equation}
This totals {$q s$ bits with $q = \lceil \alpha k \rceil$}, which matches the {transfer time $q s / C_j$ in}~\eqref{eq:delay_general}.

The target BS loads $\mathcal{C}_{k,\alpha}$ together with the partial prefill output over $[0, n-k)$, assigning each retained entry to its original position index.
As noted in Section~\ref{subsec:architecture}, the \ac{RoPE}-based position encoding preserves each entry's semantics under this assignment{. The first decoded token is assigned position $n$.}
This differs from prompt compression~\cite{llmlingua,selectivecontext}, which re-tokenizes to contiguous indices and {changes the distances between the remaining tokens}.

\section{Problem Formulation and Solution}
\label{sec:sctho}

{{Importance-aware eviction reduces the transfer volume and delay by sending selected KV entries. However, discarding the remaining entries also degrades generation quality. This introduces a trade-off between handover delay and generation quality.} In this section, we define an eviction error and minimize the delay under a constraint on this error. We solve the problem for each request. To analyze how the optimum depends on the system parameters, we then approximate the eviction error by a model.}

\subsection{Eviction Error and Problem Formulation}
\label{subsec:Eatt_eviction}
\label{subsec:Eatt}
\label{subsec:P_formulation}

{To measure the loss caused by compression, we use the share of importance that is discarded.}
Let $\mathcal{S}$ denote the retained set, consisting of the prefix $\{0, \ldots, n{-}k{-}1\}$ and the selected suffix indices $\mathcal{T}_\alpha(k)${. All positions outside $\mathcal{S}$ lose their KV cache entries.}
{We define the eviction error as the fraction of the total importance that is discarded,}
\begin{equation}
    E_{\mathrm{att}}(k, \alpha) = \frac{\sum_{i \notin \mathcal{S}} I(i)}{\sum_{i=0}^{n-1} I(i)},
    \label{eq:Eatt}
\end{equation}
{which} is bounded in $[0, 1]$, monotone non-increasing in $\alpha$ for fixed $k$, and satisfies $E_{\mathrm{att}}(k, 1) = 0$ and $E_{\mathrm{att}}(0, \alpha) = 0$.
{In Section~\ref{subsec:powerlaw}, we model $E_{\mathrm{att}}$ as a function of the suffix fraction and $\alpha$. This model makes the optimum tractable for analysis.}
The end-task quality $Q$ is task-dependent, so we use $E_{\mathrm{att}}$ as a quality proxy and characterize the {relationship between $E_{\mathrm{att}}$ and $Q$} empirically in Section~\ref{sec:experiments}.

With the delay model $D(k,\alpha)$ from~\eqref{eq:delay_general} and the eviction error $E_{\mathrm{att}}$ from~\eqref{eq:Eatt}, we formulate a constrained delay minimization over $k$ and $\alpha$.
Because $\alpha < 1$ couples delay to quality, the problem {includes a quality constraint,}
\begin{align}
    {\text{(P1)}} \quad &\min_{k,\, \alpha} \; D(k, \alpha)
    \notag\\& \text{s.t.} \;\;
    E_{\mathrm{att}}(k, \alpha) \leq \varepsilon,
    \quad k \in [0, n], \; \alpha \in (0, 1].
    \label{eq:P_main}
\end{align}
{(P1)} takes an eviction error tolerance $\varepsilon$ and returns the minimum achievable delay. {A smaller tolerance $\varepsilon$ forces a larger $\alpha$ and raises the delay.}

{The tolerance $\varepsilon$ bounds $E_{\mathrm{att}}$, not the answer quality. The answer quality that a task keeps at a given $E_{\mathrm{att}}$ is known only after decoding. A rule that predicts it before decoding is left for future work. If the task category of a request is known in advance, for example from the type of service, the threshold of that category measured in advance can be used as $\varepsilon$. Otherwise, we set $\varepsilon$ of each model to the largest value at which all five task categories in our evaluation keep a normalized quality of at least $0.95$ in Section~\ref{sec:experiments}. This rule gives $\varepsilon = 0.083$ for Llama-3.1-8B and $\varepsilon = 0.070$ for Llama-3.1-70B. These values meet the quality target of every task in our evaluation and do not depend on the task.
The source \ac{BS} holds the importance scores $I(i)$ of the current request and can therefore compute $E_{\mathrm{att}}$ exactly. Section~\ref{subsec:P_main} uses these scores to solve {(P1)} for each request.}

\subsection{\texorpdfstring{{{Per-Request Solution of (P1)}}}{Per-Request Solution of (P1)}}
\label{subsec:P_main}

{In this subsection, we solve {(P1)} for one request {with its own importance scores}. The source \ac{BS} holds the importance scores $I(i)$ of the current request, so it can compute $E_{\mathrm{att}}$ for any $k$ and $\alpha$. For a split $k$, let $q_{\min}(k) = \min\{q : E_{\mathrm{att}}(k, q/k) \le \varepsilon\}$ be the smallest number of retained suffix entries that meets the tolerance. The source \ac{BS} obtains $q_{\min}(k)$ from the top-$q$ entries of the suffix. {When the suffix length increases from $k$ to $k+1$, retaining the newly added token while keeping the previous selection unchanged preserves the discarded set and thus its eviction error, implying $q_{\min}(k+1)\leq q_{\min}(k)+1$. Conversely, retaining the same number ($q$) of tokens in the enlarged suffix cannot reduce the eviction error, i.e., $E_{\mathrm{att}}(k+1,q/(k+1))\geq E_{\mathrm{att}}(k,q/k)$, implying $q_{\min}(k+1)\geq q_{\min}(k)$. Hence,} $q_{\min}(k)$ is nondecreasing in $k$ with increments in $\{0, 1\}$. Over $1 \le k \le n-1$, the transfer time $q_{\min}(k) s / C_j$ is therefore nondecreasing, and the prefill time $T_p(n-k)$ is decreasing. {Consequently, the maximum of these two times first decreases and then increases with $k$. We use bisection to locate their crossing point and evaluate the neighboring integer candidates to identify the minimum delay.} {The bisection starts from the split $k_0$ that Proposition~\ref{prop:P_closed_form} in Section~\ref{subsec:approx_analysis} gives for an average request. Because $\alpha^\star$ of Proposition~\ref{prop:P_closed_form} depends only on $n$, $C_j$, and $\varepsilon$, $k_0$ can be computed in advance. The source \ac{BS} computes $q_{\min}(k_0)$ from the scores of the current request. As $k$ grows by one token, the prefill time decreases by $1/P$ and the transfer time increases by $0$ or $s/C_j$. The gap $d = T_p(n-k_0) - q_{\min}(k_0) s / C_j$ therefore limits the crossing to the range between $k_0 + d/(1/P + s/C_j)$ and $k_0 + dP$, and the bisection runs only within this range. The starting point changes the search range but not the result.} Algorithm~\ref{alg:exact} compares this candidate with $k = n$, which uses no prefill, and with $k = 0$, which uses no transfer. The comparison uses the full delay~\eqref{eq:delay_general} including $T_{\mathrm{asm}}$. {At a fixed $q$, $T_{\mathrm{asm}}$ decreases as $k$ grows, so the minimum of~\eqref{eq:delay_general} can lie a few tokens beyond the crossing. Compared with a search over every integer $k$, Algorithm~\ref{alg:exact} gives a longer delay for 7\% to 31\% of the requests and bandwidths in Section~\ref{sec:experiments}, by at most 0.023~ms or 0.04\%.} Algorithm~\ref{alg:exact} satisfies $E_{\mathrm{att}} \le \varepsilon$ for every request and takes {0.43~ms for Llama-3.1-8B and 0.32~ms for Llama-3.1-70B at $n = 8{,}192$ and $C = 50$~Gbps, as the median over requests. At $n = 8{,}192$, this time is less than 2\% of the handover delays} in Section~\ref{sec:experiments}. We use Algorithm~\ref{alg:exact} at runtime and for all delay results in Section~\ref{sec:experiments}.}

\begin{algorithm}[t]
    
    \caption{{Per-request solution of (P1)}}
    \label{alg:exact}
    \begin{algorithmic}[1]
        \REQUIRE Importance scores $I(i)$, tolerance $\varepsilon$, $C_j$, $s$, $t_0$, $P$, $T_{\mathrm{asm}}${, and the split $k_0$ from~\eqref{eq:P_main_k_opt}}
        \STATE For a given $k$, compute $q_{\min}(k)$ from the top-$q$ suffix scores, with $q_{\min}(0) = 0$
        \STATE {Compute $d = T_p(n-k_0) - q_{\min}(k_0) s / C_j$. Let $[k_{\mathrm{lo}}, k_{\mathrm{hi}}]$ be the range between $k_0 + d/(1/P + s/C_j)$ and $k_0 + dP$, rounded down and clipped to $[1, n-1]$}
        \STATE Find the largest $\hat{k} \in {[k_{\mathrm{lo}}, k_{\mathrm{hi}}]}$ with $q_{\min}(\hat{k}) s / C_j \le T_p(n - \hat{k})$ by bisection, or set $\hat{k} = 1$ if none exists
        \STATE $\mathcal{K} \leftarrow \{0, n\} \cup \big(\{\hat{k}, \hat{k}+1\} \cap [1, n-1]\big)$
        \STATE $k^\star \leftarrow$ the $k \in \mathcal{K}$ that minimizes~\eqref{eq:delay_general} with $q = q_{\min}(k)$
        \RETURN $k^\star$ and $q^\star = q_{\min}(k^\star)$
    \end{algorithmic}
\end{algorithm}

\subsection{\texorpdfstring{{Approximate Eviction-Error Model}}{Approximate Eviction-Error Model}}
\label{subsec:powerlaw}
\label{sec:eatt_validation}

\begin{figure}[t]
    \centering
    \subfloat[{$E_{\mathrm{att}}$ vs.\ $\alpha$ on real suffixes ($n={8{,}192}$).}]{%
        \includegraphics[width=0.8\columnwidth]{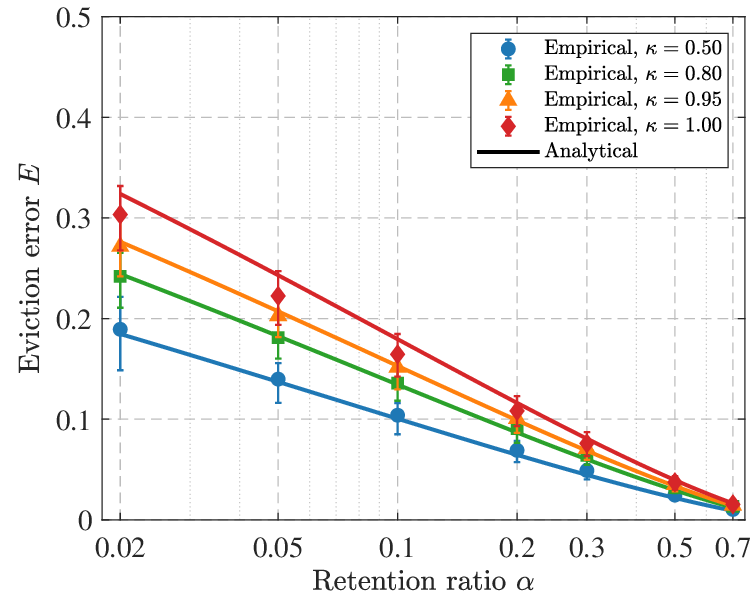}%
        \label{fig:eatt_lemma}}\hfill
    \subfloat[{Suffix importance ratio $\rho(\kappa)$ ($n={1{,}024}$).}]{%
        \includegraphics[width=0.8\columnwidth]{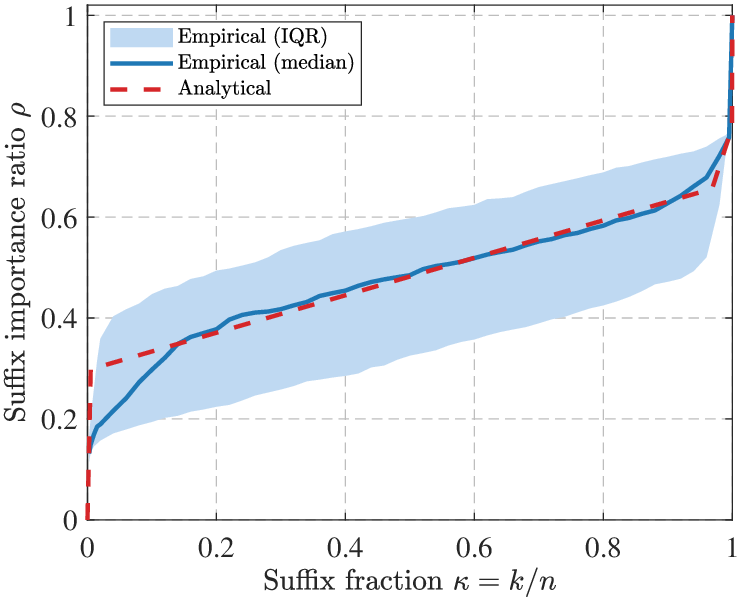}%
        \label{fig:eatt_rhok}}
    \caption{Model validation {on suffixes of the attention scores measured on Llama-3.1-8B-Instruct}. {(a)~Eviction error measured on suffixes for $\kappa \in \{0.5, 0.8, 0.95, 1\}$ and the approximate model~\eqref{eq:Eatt_powerlaw}. Markers show the mean over requests, bars show the range between the 25th and 75th percentiles over requests, and lines show the model. (b)~Measured suffix importance ratio $\rho(\kappa)$, shown as the median and the range between the 25th and 75th percentiles over requests, and the model~\eqref{eq:rho_k}. At $\kappa = 1$, the measured ratio includes position~$0$, which is always retained.}}
    \label{fig:eatt_validation}
\end{figure}

{Algorithm~\ref{alg:exact} gives the optimum of each request but does not show how the optimum depends on the bandwidth, the prefill cost, and the tolerance. To obtain this dependence in closed form, we approximate $E_{\mathrm{att}}$ by a function of the suffix fraction $\kappa = k/n$ and the retention ratio $\alpha$. The importance scores $I(i)$ vary across requests and tasks, so this model describes an average request.
Our method compresses the suffix of the last $k$ tokens rather than a globally ranked set of tokens. We therefore model $E_{\mathrm{att}}$ directly on suffixes of measured attention scores.
A power law fitted to the globally ranked importance~\cite{h2o} does not describe suffixes. On our measured scores, the exponent fitted inside a suffix changes with the suffix length.
The eviction error factors exactly as
\begin{equation}
    E_{\mathrm{att}}(k, \alpha) = \rho(\kappa; n)\, \Phi(\alpha; \kappa, n),
    \label{eq:Eatt_rho}
\end{equation}
where $\rho(\kappa;n) = \sum_{i=n-k}^{n-1} I(i) / \sum_{i=0}^{n-1} I(i)$ is the suffix importance ratio, and $\Phi$ is the fraction of the suffix importance discarded by the top-$\alpha$ selection. We model the two factors as follows.

Fig.~\ref{fig:eatt_rhok} shows the measured suffix importance ratio $\rho(\kappa)$. Even a short suffix holds the share $\rho_0(n)$, because the last tokens of the sequence carry much importance. The ratio then increases almost linearly with slope $\rho_1$ over the middle of the sequence and rises steeply over the first $m$ tokens. Position~$0$ holds the share $w_0(n)$. It carries the largest importance and is therefore always retained by the top-$\alpha$ selection. We model the share of importance that can be evicted from the suffix by two linear terms {and a short linear segment near $\kappa = 0$} as
\begin{equation}
    {\begin{aligned}\tilde\rho(\kappa;n) &= \begin{cases} (\kappa/\kappa_0)\,\bar\rho(\kappa_0;n), & 0 \le \kappa < \kappa_0,\\ \bar\rho(\kappa;n), & \kappa_0 \le \kappa \le 1, \end{cases}\\ \bar\rho(\kappa;n) &= \max\big\{\rho_0(n) + \rho_1 \kappa,\; 1 - w_0(n) - \rho_2(n)(1 - \kappa)\big\}.\end{aligned}}
    \label{eq:rho_k}
\end{equation}
In {$\bar\rho$}, the first term describes the middle of the sequence, and the second term describes the first $m$ tokens. We set the slope of the second term to $\rho_2(n) = (n/m)\big[1 - w_0(n) - \rho_0(n) - \rho_1 (1 - m/n)\big]$ so that the two terms are equal at $\kappa = 1 - m/n$. For $\kappa < {\kappa_0 = }0.005$, $\tilde\rho$ decreases linearly to $0$ at $\kappa = 0$. We use $\rho_0(n) = a_0 + a_1 \ln(n/1024)$ and $w_0(n) = w_{0,a} + w_{0,b} \ln(n/1024)$. Among $\ln n$, $1/n$, and $1/\sqrt{n}$, the logarithm gives the smallest error when the model is fitted to four of the five tested context lengths and used to predict the remaining one. The value 1024 is the shortest tested context length, so $a_0$ and $w_{0,a}$ are the values at $n = {1{,}024}$. For $k < n$, the first tokens lie in the prefix and are never evicted.

For the share discarded within the suffix, a ranked power law approximates $\Phi$ by $1 - \alpha^{\gamma}$ with a constant exponent $\gamma$. {This form holds when the ranked importance scores decay as a power law, which has been observed for the attention scores of LLMs~\cite{h2o,powerlaw_sifting}.} On our measured scores, the exponent that fits $\Phi$ increases as $\alpha$ decreases. We therefore let the exponent grow slowly as $\alpha$ decreases and use
\begin{equation}
    \tilde\Phi(\alpha; \kappa, n) = 1 - \alpha^{\gamma(\kappa, n)\, (\ln 1/\alpha)^{\beta - 1}},
    \label{eq:powerlaw}
\end{equation}
where $\gamma(\kappa, n) = b_0 + b_1 \ln(n/1024) + b_2 \big(\min(\kappa, 1 - m/n) - 1/2\big)$. With $\beta = 1$, $\tilde\Phi$ is the power law $1 - \alpha^{\gamma}$. With $\beta > 1$, the exponent is larger for smaller $\alpha$. When $\beta$ is fitted separately for each context length, it is between $1.32$ and $1.38$. Without $\beta$, the largest prediction error at the context length left out of the fit is $62\%$, and with $\beta$, it is $15\%$.
Combining the two factors, the approximate eviction error is
\begin{equation}
    \hat{E}_{\mathrm{att}}(k, \alpha; n) = \tilde\rho(\kappa; n) \Big[ 1 - \alpha^{\gamma(\kappa, n)\, (\ln 1/\alpha)^{\beta - 1}} \Big].
    \label{eq:Eatt_powerlaw}
\end{equation}
The function $\tilde\Phi$ is strictly decreasing in $\alpha$ with $\tilde\Phi(1) = 0$. The functions $\tilde\rho$ and $\gamma$ are nondecreasing in $\kappa$.

We fit the parameters separately for Llama-3.1-8B and Llama-3.1-70B. For Llama-3.1-8B, we use the scores measured at $n$ from {1{,}024} to {12{,}288}. The fitted values are $m = 32$ tokens, $a_0 = 0.297$, $a_1 = 0.023$, $\rho_1 = 0.371$, $w_{0,a} = 0.221$, $w_{0,b} = -0.013$, $b_0 = 0.087$, $b_1 = -0.0087$, $b_2 = 0.027$, and $\beta = 1.344$. We fit the model to four of the five context lengths and predict the eviction error at the remaining length. Over the five choices of the remaining length, the mean prediction error of $\hat{E}_{\mathrm{att}}$ is between $3.0\%$ and $4.5\%$ for $\kappa \ge 0.5$ and $0.02 \le \alpha \le 0.7$, as listed in Table~\ref{tab:approx_accuracy}. Fig.~\ref{fig:eatt_validation} compares the model with measurements on actual suffixes.

For Llama-3.1-70B, we use the scores measured on the same prompts at $n = 1{,}024$, $4{,}096$, and $8{,}192$. The fitted values are $w_{0,a} = 0.301$, $a_0 = 0.214$, $\rho_1 = 0.395$, $b_0 = 0.103$, $b_1 = -0.0059$, $b_2 = 0.053$, and $\beta = 1.277$. The mean prediction error is between $4.1\%$ and $5.6\%$. A separate fit is needed because the 70B importance is less concentrated outside position~$0$ than the 8B importance. The model fitted to Llama-3.1-8B underestimates the 70B eviction error by 15\% to 21\% at $n$ from {4{,}096} to {8{,}192}.}

{
\begin{table}[t]
    \centering
    \caption{Accuracy of the approximate model~\eqref{eq:Eatt_powerlaw} for $\kappa \ge 0.5$ and $0.02 \le \alpha \le 0.7$, and accuracy of its solution applied to every request (Llama-3.1-8B, measured delay-model parameters).}
    \label{tab:approx_accuracy}
    \footnotesize
    \setlength{\tabcolsep}{3pt}
    \begin{tabular}{lcccccccc}
        \toprule
        & \multicolumn{2}{c}{Mean pred.\ error} & \multicolumn{3}{c}{Violation rate [\%]} & \multicolumn{3}{c}{Delay vs.\ {Alg.~\ref{alg:exact}} [\%]} \\
        \cmidrule(lr){2-3}\cmidrule(lr){4-6}\cmidrule(lr){7-9}
        $n$ & 8B$^{a}$ & 70B$^{b}$ & $\varepsilon{=}0.05$ & $0.083$ & $0.20$ & $\varepsilon{=}0.05$ & $0.083$ & $0.20$ \\
        \midrule
        1,024  & 3.0\% & 4.1\% & 39 & 39 & 41 & $+3$ & $+5$ & $+6$ \\
        2,048  & 4.3\% & $-$   & $-$ & $-$ & $-$ & $-$ & $-$ & $-$ \\
        4,096  & 3.8\% & 4.2\% & 46 & 43 & 35 & $+1$ & $+3$ & $+10$ \\
        8,192  & 4.5\% & 5.6\% & 56 & 54 & 39 & $-3$ & $-2$ & $+10$ \\
        12,288 & 3.9\% & $-$   & $-$ & $-$ & $-$ & $-$ & $-$ & $-$ \\
        \bottomrule
        \multicolumn{9}{l}{\scriptsize $^{a}$Predicted by the model fitted to the other four lengths.}\\
        \multicolumn{9}{l}{\scriptsize $^{b}$Fitted to 70B scores at $n = 1{,}024$, $4{,}096$, and $8{,}192$.}\\
        \multicolumn{9}{l}{\scriptsize Violation rate is the share of requests with $E_{\mathrm{att}} > \varepsilon$, averaged over $C$.}\\
        \multicolumn{9}{l}{\scriptsize Delay is relative to the median delay of Algorithm~\ref{alg:exact}, which has no violation.}
    \end{tabular}
\end{table}
}

\subsection{\texorpdfstring{{Analysis with the Approximate Model}}{Analysis with the Approximate Model}}
\label{subsec:approx_analysis}

{To analyze how the optimum depends on $C_j$, $P$, $t_0$, $s$, $\varepsilon$, and $n$, we solve {(P1)} with the approximate model~\eqref{eq:Eatt_powerlaw} in place of $E_{\mathrm{att}}$. We treat $\alpha$ {and $k$} as continuous and $T_{\mathrm{asm}}$ as a constant, since $T_{\mathrm{asm}}$ varies only by a few milliseconds over $k$ and $q$.
For any fixed $\alpha$, the minimizer of $D(k, \alpha)$ over $k$ is either the point at which the {transfer time equals the prefill time} or $k = n$. {This reduces {(P1)} to a search over $\alpha$. Let $R \triangleq C_j / (sP)$ and $\tau \triangleq P t_0 / n$. {Here, $R$ represents the ratio of KV cache transfer throughput to prefill throughput, while $\tau$ measures the fixed prefill cost $t_0$ relative to the full-context prefill time $n/P$.}} Setting $\alpha k s / C_j = t_0 + (n-k)/P$ gives}
\begin{equation}
    {\begin{aligned}
    \frac{k^\star(\alpha)}{n} &= \min\!\left\{ \frac{(1+\tau) R}{\alpha + R},\, 1 \right\},\\
    D^{\star}(\alpha) &= T_{\mathrm{asm}} + \frac{n}{P} \cdot
    \begin{cases}
        \dfrac{(1+\tau)\,\alpha}{\alpha + R}, & \alpha > \tau R,\\[6pt]
        \dfrac{\alpha}{R}, & \alpha \le \tau R,
    \end{cases}
    \end{aligned}}
    \label{eq:sctho_k_opt}
\end{equation}
{{When $\alpha > \tau R$, the optimal split balances the transfer and prefill times. Otherwise, transferring the entire compressed KV cache takes no longer than the fixed prefill cost $t_0$, yielding $k^\star = n$.} With $t_0 = 0$, \eqref{eq:sctho_k_opt} reduces to the balanced split $k^\star(\alpha) = {n R / (\alpha + R)}$ of the delay model without fixed costs.}
Substituting $k^\star(\alpha)$ into eq.~{\eqref{eq:Eatt_powerlaw}} gives the error along the optimal split{,}
\begin{equation}
    {E_{\mathrm{att}}^{\star}(\alpha) = \tilde\rho\big(\kappa^\star(\alpha); n\big)\, \tilde\Phi\big(\alpha; \kappa^\star(\alpha), n\big),}
    \label{eq:Eatt_star}
\end{equation}
{where $\kappa^\star(\alpha) = k^\star(\alpha)/n$.}
{Two monotonicity properties at the optimal split follow from} eq.~\eqref{eq:sctho_k_opt} and eq.~\eqref{eq:Eatt_star}{.}

\begin{lemma}[Monotonicity at the optimal split]
\label{lem:monotonicity}
On $\alpha \in (0, 1]$ with $k = k^{\star}(\alpha)${, the following hold.}
\begin{enumerate}[label=\textup{(\roman*)}, nosep, leftmargin=2em]
    \item $D^{\star}(\alpha)$ is strictly increasing in $\alpha$.
    \item $E_{\mathrm{att}}^{\star}(\alpha) \triangleq {\hat{E}_{\mathrm{att}}}(k^{\star}(\alpha), \alpha)$ is {strictly decreasing} in $\alpha$, with $E_{\mathrm{att}}^{\star}(\alpha) \to {1 - w_0(n)}$ as $\alpha \to 0$ and $E_{\mathrm{att}}^{\star}(1) = 0$.
\end{enumerate}
As $\alpha$ decreases, $k^{\star}(\alpha)$ {{either increases or remains unchanged}}, shrinking the prefill-recovered prefix{. At the same time,} the top-$\alpha$ selection retains fewer suffix entries, so more importance mass is evicted. {Both effects raise $E_{\mathrm{att}}^{\star}$, because $\tilde\rho$ and $\gamma$ are nondecreasing in $\kappa$ and $\Phi$ is strictly decreasing in $\alpha$.}
\end{lemma}

Since Lemma~\ref{lem:monotonicity}(i) {gives a lower delay for a smaller $\alpha$} while Lemma~\ref{lem:monotonicity}(ii) requires $\alpha$ to be large enough to satisfy $E_{\mathrm{att}}^{\star}(\alpha) \leq \varepsilon$, the {(P1)} optimum lies at the smallest $\alpha$ consistent with this error tolerance.
We now derive this optimal $\alpha^{\star}$.

\begin{proposition}[Optimal compression ratio]
\label{prop:P_closed_form}
For any $\varepsilon \in {(0, 1 - w_0(n))}$, substituting $E_{\mathrm{att}}^{\star}(\alpha) = \varepsilon$ into eq.~\eqref{eq:Eatt_star} and rearranging, the optimal $\alpha^{\star}$ of {(P1)} {under the approximate model} is the unique root of
\begin{equation}
    {h(\alpha) \;\triangleq\; \tilde\rho\big(\kappa^\star(\alpha); n\big)\, \tilde\Phi\big(\alpha; \kappa^\star(\alpha), n\big) \;-\; \varepsilon \;=\; 0}
    \label{eq:alpha_constraint}
\end{equation}
on $(0, 1]$.
The corresponding optimal split and delay are
\begin{align}
    {k^{\star}} &{= n \min\!\left\{ \frac{(1+\tau) R}{\alpha^{\star} + R},\, 1 \right\},}
    \label{eq:P_main_k_opt} \\
    {D^{\star}} &{= D^{\star}(\alpha^{\star}),}
    \label{eq:P_main_D_opt}
\end{align}
{where $D^{\star}(\cdot)$ is given in~\eqref{eq:sctho_k_opt}.}
At the optimum, $E_{\mathrm{att}}^{\star}(\alpha^{\star}) = \varepsilon$ and the {transfer time equals the prefill time}{{} if $\alpha^\star > \tau R$. Otherwise, $k^\star = n$}.
\end{proposition}

\begin{proof}
For any feasible $(k, \alpha)$, $D(k, \alpha) \geq D^{\star}(\alpha)$ with equality iff $k = k^\star(\alpha)$.
By Lemma~\ref{lem:monotonicity}(i), $D^{\star}$ is minimized at the smallest feasible $\alpha$, which by Lemma~\ref{lem:monotonicity}(ii) is the value satisfying $E_{\mathrm{att}}^{\star}(\alpha) = \varepsilon$.
Substituting eq.~\eqref{eq:Eatt_star} into the constraint $E_{\mathrm{att}}^{\star}(\alpha) = \varepsilon$ yields~\eqref{eq:alpha_constraint}.
Uniqueness follows from $h$ being continuous and strictly decreasing on $(0,1]$.
\end{proof}
Observe that {$h(0^{+}) = 1 - w_0(n) - \varepsilon > 0$ and $h(1) = -\varepsilon < 0$}. Since $h$ is strictly decreasing, eq.~\eqref{eq:alpha_constraint} is solvable by bisection.

{Proposition~\ref{prop:P_closed_form} describes an average request. The importance distribution differs across requests. Applied to every request, the solution therefore violates $E_{\mathrm{att}} \le \varepsilon$ for 35\% to 56\% of the requests, as listed in Table~\ref{tab:approx_accuracy}. The delay of this solution is between $3\%$ below and $10\%$ above the median delay of Algorithm~\ref{alg:exact}. {Algorithm~\ref{alg:exact} therefore starts from the split of Proposition~\ref{prop:P_closed_form} and corrects it with the scores of each request, as described in Section~\ref{subsec:P_main}. Proposition~\ref{prop:P_closed_form} also shows how the optimum depends on the system parameters. Section~\ref{sec:bottleneck} gives the design guidelines that follow from this analysis.} For Llama-3.1-70B at $n = {8{,}192}$, $C = 50$~Gbps, and $\varepsilon = 0.070$, the model fitted to the 70B scores gives $D^\star = 167.5$~ms. The median of Algorithm~\ref{alg:exact} over requests is 169.0~ms.}

We refer to this quality-constrained handover scheme as \emph{compressed cache-token HO} (\cctho{}).
{The solution~\eqref{eq:alpha_constraint}--\eqref{eq:P_main_D_opt} shows how the optimum changes with the tolerance.}

\begin{corollary}[Tolerance-driven compression]
\label{cor:tol_driven}
Along the optimal solution of~{(P1)} with $C_j$ fixed, as the quality tolerance $\varepsilon$ increases{, the following hold.}
\begin{enumerate}[label=\textup{(\roman*)}, nosep, leftmargin=2em]
    \item $\alpha^{\star}$ strictly decreases{, so the suffix is compressed more}.
    \item $k^{\star}$ {does not decrease and strictly increases until it reaches $n$} {so the suffix region grows}.\footnote{Note that the suffix region only defines the candidate tokens for eviction{. The} actual number of tokens transferred via backhaul is determined by $\lceil \alpha k \rceil$, and thus is not necessarily {equal to} the suffix size.}
    \item $(n - k^{\star})/n$ {{either decreases or remains unchanged}, so the lossless prefix becomes shorter}.
\end{enumerate}
\end{corollary}
\begin{proof}
(i)~$E_{\mathrm{att}}^{\star}(\alpha)$ is {strictly decreasing} in~$\alpha$ (Lemma~\ref{lem:monotonicity}(ii)), so a larger $\varepsilon$ is met by a smaller~$\alpha^{\star}$.
(ii)~From eq.~\eqref{eq:sctho_k_opt}, {$\partial (k^{\star}/n)/\partial \alpha = -(1+\tau) R / (\alpha + R)^2 < 0$ for $\alpha > \tau R$, and $k^\star = n$ for $\alpha \le \tau R$. Combined} with (i), a larger $\varepsilon$ yields a smaller $\alpha^{\star}$ and hence a {larger or equal} $k^{\star}$.
(iii)~$(n - k^{\star})/n = {1 - \kappa^\star(\alpha^\star)}$ is {nondecreasing} in $\alpha$.
\end{proof}

{When $\varepsilon$ grows, the optimum both expands the suffix and compresses it more.}
The two adjustments reinforce each other, since a smaller
$\alpha^{\star}$ reduces the volume of the transferred cache and
frees backhaul capacity for the expanded suffix.
{Fig.~\ref{fig:occupancy} shows that, for Llama-3.1-8B at $n = {8{,}192}$ and $C = 10$~Gbps, relaxing $\varepsilon$ from $0.05$ to $0.20$ shrinks the prefix from 31\% to 4\% of the context and reduces the median delay from 203~ms to 43~ms.}
In the limit $\varepsilon \to 0$, $\alpha^{\star} \to 1$ and
$k^{\star}$ converges to {$n \min\{(1+\tau)R/(1+R),\, 1\}$}, recovering
the uncompressed cache-token split of~\cite{ctho}{{} with the fixed prefill cost included}.

The optimal strategy also depends on the available bandwidth, as formalized in the following Remark.

\begin{remark}[Bandwidth-dependent compression]
\label{rem:bw_driven}
The optimal retention ratio $\alpha^{\star}$ is {nondecreasing} in the available bandwidth~$C_j${. It strictly increases while $k^\star < n$ and stays at the compression-only value once $k^\star = n$.
{While $k^\star < n$,} $\kappa^\star(\alpha)$ in~\eqref{eq:sctho_k_opt} increases with $R$. This raises $\tilde\rho$ and $\gamma$ and hence $E_{\mathrm{att}}^{\star}(\alpha)$ at every $\alpha$. A larger $\alpha$ is then needed to meet $E_{\mathrm{att}}^{\star} = \varepsilon$. {Once $k^\star = n$,} $E_{\mathrm{att}}^{\star}$ does not depend on $C_j$.}
\end{remark}

{At finite bandwidth, $k^{\star} < n$ keeps position~$0$ and the first tokens in the prefix. The prefix is prefilled without loss. The suffix then carries a smaller share $\tilde\rho$ of the importance. The constraint therefore allows a larger evicted fraction $\Phi$ within the suffix than compression-only transfer with $k = n$. For example, for Llama-3.1-8B at $n = {8{,}192}$ and $\varepsilon = 0.083$, compression-only transfer needs $\alpha = 0.275$. The optimal split needs $\alpha^{\star} = 0.105$, $0.217$, and $0.260$ at $C = 1$, $10$, and $50$~Gbps as medians over requests, as described by Remark~\ref{rem:bw_driven}.
A smaller $C_j$ shortens the suffix to reduce the traffic. A larger $\varepsilon$ lengthens the suffix. In both cases, $\alpha^{\star}$ decreases and the suffix is compressed further.}

\subsection{Special Cases and Baselines Recovered}
\label{subsec:special_cases}

The proposed formulation optimizes over two continuous parameters, $k$ and $\alpha$.
{Fixing either parameter at an extreme value reduces \cctho{} to an existing handover method. These methods are uncompressed cache-token transfer~\cite{ctho}, full cache transfer (\cho{}), and token handover (\tho{}). Each serves as a baseline for measuring the gain of the joint optimization.}
\begin{itemize}[nosep,leftmargin=*]
    \item {$k = 0$, no transfer (\tho{}).}
    All $n$ tokens are prefilled locally{, $E_{\mathrm{att}} = 0$, and} {$D = T_p(n) = t_0 + n/P$}.
    \item {$k = n$ and $\alpha = 1$, no prefill and no compression (\cho{}).}
    The entire KV cache is transferred without eviction, giving {$D^{\cho} = ns/C_j + T_{\mathrm{asm}}(0, n)$}.
    \item {$\alpha = 1$ or $\varepsilon = 0$, uncompressed transfer}~\cite{ctho} {{(\ctho{})}.}
    $E_{\mathrm{att}}(k, 1) = 0$ for all $k$, so any $\varepsilon \geq 0$ is satisfied, and eq.~\eqref{eq:sctho_k_opt} specializes to {$k^\star(1) = n \min\{(1+\tau)R/(1+R),\, 1\}$}, recovering the joint cache-token split of~\cite{ctho}.
    \item {$k = n$, no prefill (\ccho{}).}
    With no local prefill, the prefix contribution {is zero} and the eviction error reduces to the suffix-only form
    \begin{equation}
        E_{\mathrm{att}}^{\ccho}(\alpha) = \frac{\sum_{i \notin \mathcal{T}_\alpha(n)} I(i)}{\sum_{i=0}^{n-1} I(i)}.
        \label{eq:Eatt_scho}
    \end{equation}
    The delay collapses to {$D(n, \alpha) = \alpha n s/C_j + T_{\mathrm{asm}} \approx \alpha \cdot D^{\cho}$, where $D^{\cho}$} is the full cache transfer delay, and {(P1)} becomes a one-dimensional level-set selection
    \begin{equation}
        \alpha^\star(\varepsilon) \;=\; \min \big\{ \alpha \in (0, 1] \; : \; E_{\mathrm{att}}^{\ccho}(\alpha) \leq \varepsilon \big\},
        \label{eq:scho_alpha_opt}
    \end{equation}
    yielding $D^{\ccho*}(\varepsilon) {\approx} \alpha^\star(\varepsilon) \cdot D^{\cho}$ and speedup {of about} $1/\alpha^\star(\varepsilon)$ over \cho{}.
    We refer to this cache-only, compute-free specialization as compressed cHO (\ccho{}){. It is the special case of \cctho{} without local prefill.
    At $k = n$, no prefill call is made, so the prefill time is zero instead of $t_0$. Any prefix prefill costs at least $t_0$. The \ccho{} scheme is therefore also the optimum of {(P1)} when the compressed cache can be transmitted within $t_0$. This happens at high bandwidth and short contexts. In this case, \cctho{} {is the same as} \ccho{}.}
\end{itemize}
For instance, the $\alpha = 1$ solution indicates that compression is unnecessary when the backhaul can {transmit} the full cache within the {target delay}, while $k = 0$ indicates that local prefill alone suffices when {$T_p(n)$} already meets the latency target.

\subsection{\texorpdfstring{{Design Guidelines from the Analysis}}{Design Guidelines from the Analysis}}
\label{sec:bottleneck}

{The closed form~\eqref{eq:sctho_k_opt} gives three relations that can be used to plan a handover system. The first is the speedup of compression. The second is the bandwidth needed for a target speedup. The third is the bandwidth above which the target \ac{BS} needs no prefill.}
The speedup of \cctho{} over the uncompressed case {with $\alpha = 1$} at the optimal split follows from eq.~\eqref{eq:sctho_k_opt}{{} when both splits are interior with $\alpha > \tau R$ and $T_{\mathrm{asm}}$ is neglected. In this case, the factor $1+\tau$ cancels, and}
\begin{equation}
    \eta(\alpha) \triangleq \frac{D^{\star}(\alpha\!=\!1)}{D^{\cctho\star}(\alpha)} = \frac{\alpha\, s\, P + C_j}{\alpha(s P + C_j)},
    \label{eq:speedup}
\end{equation}
with $\eta(1) = 1$ {since no compression is applied}, $\eta \to 1/\alpha$ as $C_j \to \infty$ {because both methods rely solely on KV cache transfer, with compression reducing the transferred volume by a factor of $\alpha$}, and $\eta \to 1$ as $C_j \to 0${, because both methods converge to the prefill-only delay $T_p(n)$}.
{The speedup is small while $C_j \ll \alpha s P$ and approaches $1/\alpha$ when $C_j \gg \alpha s P$. At $C_j = \alpha s P$, sending the compressed entries of one token takes as long as prefilling one token, and $\eta = 2/(1+\alpha)$. With the median $\alpha^\star$ over requests,~\eqref{eq:speedup} is within 2.4\% of the measured speedup for both models at $n = 8{,}192$. For Llama-3.1-8B at $C = 10$~Gbps, both are 2.43.}
When $M$ UEs share the backhaul {with $C_j = C_{\mathrm{total}}/M$}, the per-UE bandwidth shrinks accordingly.
For a target speedup $\eta_{\min} > 1$, rearranging eq.~\eqref{eq:speedup} and substituting $\alpha = \alpha^\star(\varepsilon)$ gives the minimum per-UE bandwidth that simultaneously meets quality target $\varepsilon$ and speedup $\eta_{\min}${,}
\begin{equation}
    C_j^{\min}(\eta_{\min}, \varepsilon, s, P) = \frac{(\eta_{\min} - 1)\, \alpha^\star\, s\, P}{1 - \alpha^\star\, \eta_{\min}},
    \label{eq:bw_threshold}
\end{equation}
valid for $\alpha^\star < 1/\eta_{\min}$, where $\alpha^\star$ depends on $C_j$ through eq.~\eqref{eq:alpha_constraint} and can be solved numerically.
Since $\alpha^\star$ is non-increasing in $\varepsilon$, stricter quality demands more bandwidth.

{For Llama-3.1-8B at $n = {8{,}192}$ and $\varepsilon = 0.083$, the median speedup over uncompressed transfer first reaches $\eta_{\min} = 1.5$ at $0.90$~Gbps, $2$ at $4.4$~Gbps, and $3$ at $29$~Gbps.
Because $C_j^{\min} \propto \alpha^\star s P$, the bandwidth requirement scales with the product $sP$. With the $P$ measured in Section~\ref{sec:experiments}, $sP$ is $15.2$~Gbps for Llama-3.1-8B and $4.5$~Gbps for Llama-3.1-70B. The larger model therefore reaches a given speedup at a lower bandwidth.}

{The third relation follows from the condition $\alpha \le \tau R$ in~\eqref{eq:sctho_k_opt}. When $C_j \ge \alpha^\star n s / t_0$, the target \ac{BS} needs no prefill, and \cctho{} is the same as \ccho{}. This bandwidth grows in proportion to $n$. For Llama-3.1-8B, it is about 16, 57, and 120~Gbps at $n = 1{,}024$, $4{,}096$, and $8{,}192$. These values agree with the solutions of Algorithm~\ref{alg:exact}. At $n = 1{,}024$, more than half of the requests have $k^\star = n$ above about 16~Gbps. At $n = 8{,}192$, 24\% of the requests have $k^\star = n$ at 100~Gbps. Below this bandwidth, the target \ac{BS} must keep compute for prefill during the handover.}

\section{Experimental Evaluation}
\label{sec:experiments}

\subsection{Setup}

{We use Llama-3.1-8B with $L = 32$, $H = 8$ KV heads, $d = 128$, and BF16 precision, and Llama-3.1-70B with $L = 80$, $H = 8$ KV heads, and $d = 128$.
Both models use \ac{GQA} with $H = 8$ KV heads, so the per-token size $s = 2 L H d \cdot 2$ bytes is $131{,}072$~B for the 8B model and $327{,}680$~B for the 70B model, which has $2.5\times$ more layers.}

{The parameters of the delay model~\eqref{eq:delay_general} are measured on NVIDIA A100-SXM4-80GB GPUs with BF16, batch size 1, and a single request. We use the Hugging Face Transformers library. Llama-3.1-8B runs on one GPU, and Llama-3.1-70B runs on two GPUs with its layers split between them. We prefill real LongBench prompt prefixes of 16 to $16{,}384$ tokens and take the median of 10 repetitions. We then fit $T_p(m) = t_0 + m/P$ for each model and context length and fit $T_{\mathrm{asm}}$ as a linear function of the prefilled and received token counts. Table~\ref{tab:prefill} lists the fitted values. The attention weights are already computed during inference, and aggregating them into $I(i)$ in~\eqref{eq:importance} takes 2.1~ms at $n = 8{,}192$. We use a straight line for $T_p$ because the analysis in Section~\ref{subsec:approx_analysis} needs a closed form. {For prefixes of up to 1{,}024 tokens, the line differs from the measured prefill time by at most 16\% for Llama-3.1-8B and 14\% for Llama-3.1-70B, with median differences of 7.8\% and 5.8\%. A quadratic function fitted over the same lengths has its largest difference at the same lengths, 256 to 384 tokens, so this difference is not caused by the quadratic term. At $n = 8{,}192$, the prefix chosen by Algorithm~\ref{alg:exact} has at most 1{,}024 tokens for all requests at $C \ge 40$~Gbps for Llama-3.1-8B and at $C \ge 16$~Gbps for Llama-3.1-70B. Over all prefix lengths,} the line differs from the measured prefill time by up to 27\%, and it underestimates the prefill time of the longest prefixes by 11\% to 16\%. When the measured curve replaces the line, the median delay of \cctho{} changes by $-9\%$ to $+10\%$, and the gain over \tho{} grows by 7\% to 29\%.}

We evaluate generation quality on five LongBench~\cite{longbench} task categories using Llama-3.1-8B{. The categories are Multi-Document QA with HotpotQA, 2WikiMQA, and MuSiQue, Single-Document QA with NarrativeQA, Qasper, and MultiFieldQA, Few-Shot in-context learning with TREC, TriviaQA, and SAMSum, Summarization with QMSum using the official template that includes the query, and Code completion with LCC and RepoBench-P.}
For each task and each retention ratio, we run a full prefill, extract per-layer per-head attention scores from the last query token, compute the max-mean importance $I(i) = \frac{1}{L}\sum_{\ell} \max_{h} a_{\ell,h,i}$, retain {exactly the set $\mathcal{T}_\alpha(k)$ in~\eqref{eq:Tak}}, preserve their original \ac{RoPE} positions, and decode greedily with the resulting sparse cache. {Greedy decoding is the default setting of the official LongBench evaluation code and gives the same output in every run.}
{To evaluate stochastic decoding, we also sample with temperature $0.7$ and $1.0$ and top-$p$ $0.9$ using three seeds. The default setting of the model is temperature $0.6$ and top-$p$ $0.9$.}
{Per-task scores, measured by token-level F1,} are normalized to the full-cache baseline so that $Q(1) = 100\%$ by construction{, and values above 1 are clipped to 1}.

\begin{figure}[t]
    \centering
    \includegraphics[width=\columnwidth]{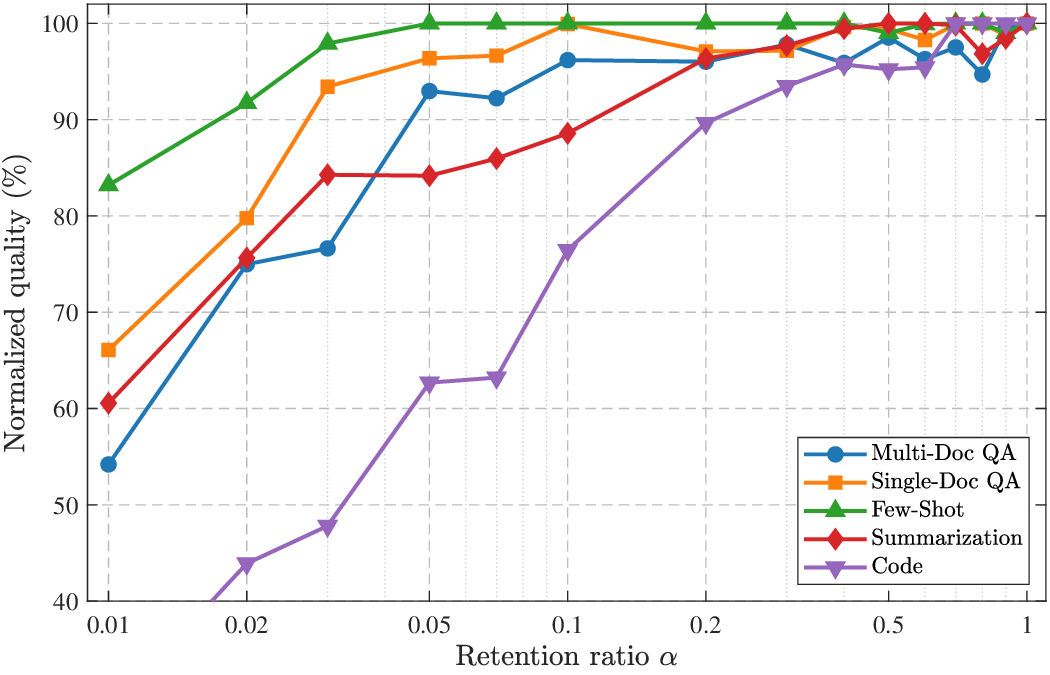}
    \caption{Retention ratio $\alpha$ vs.\ normalized quality on Llama-3.1-8B-Instruct (LongBench, {five task categories, 210 samples, $n \le 1024$, greedy decoding}). Full cache transfer ($k=n$) is applied. {Quality is normalized to the full-cache quality, and values above 1 are clipped to 1.}}
    \label{fig:eatt_quality}
\end{figure}

\begin{figure}[ht!]
    \centering
    \includegraphics[width=\columnwidth]{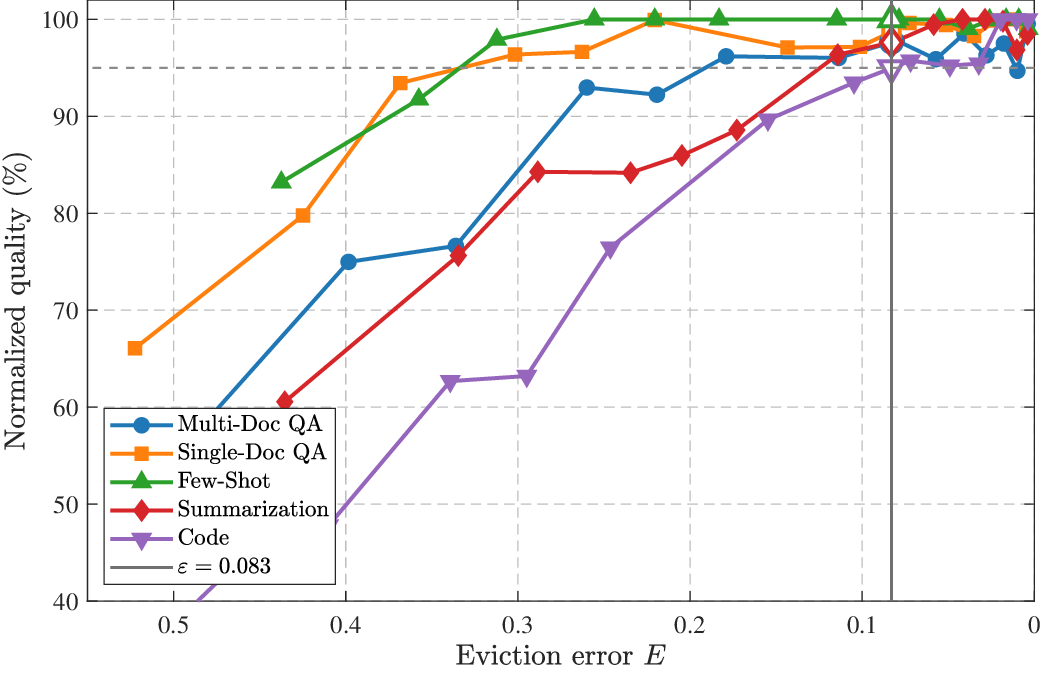}
    \caption{Normalized quality vs.\ eviction error $E_{\mathrm{att}}${, using the same data as Fig.~\ref{fig:eatt_quality}}. Full cache transfer ($k=n$) is applied. {The vertical line marks the reference tolerance $\varepsilon = 0.083$, the largest $E_{\mathrm{att}}$ at which all five task categories keep a normalized quality of at least 95\%, shown by the dashed line. Open markers show the quality of each task at $E_{\mathrm{att}} = \varepsilon$.}}
    \label{fig:quality}
\end{figure}

{Quality experiments use 210 samples, 50 each for Multi-Document QA, Single-Document QA, and Few-Shot and 30 each for Summarization and Code, at a maximum context of 1024 tokens.
We measure the answer quality of Llama-3.1-70B on the same samples with the same procedure. We exclude 15 samples for which the full-cache score of Llama-3.1-70B is zero, because their normalized quality is not defined.
For the delay results, we measure the importance score $I(i)$ of both models on the same 502 LongBench prompts, 210 at $n = {1{,}024}$, 150 at {4{,}096}, and 142 at {8{,}192}. We compute $(k^\star, q^\star)$ for each request by Algorithm~\ref{alg:exact} and report the median and the range between the 25th and 75th percentiles over requests.}
The backhaul bandwidth ranges from 1 to 100~Gbps and context lengths from {1{,}024} to {{8{,}192}} tokens.

{
\begin{figure}[t]
    \centering
    \includegraphics[width=\columnwidth]{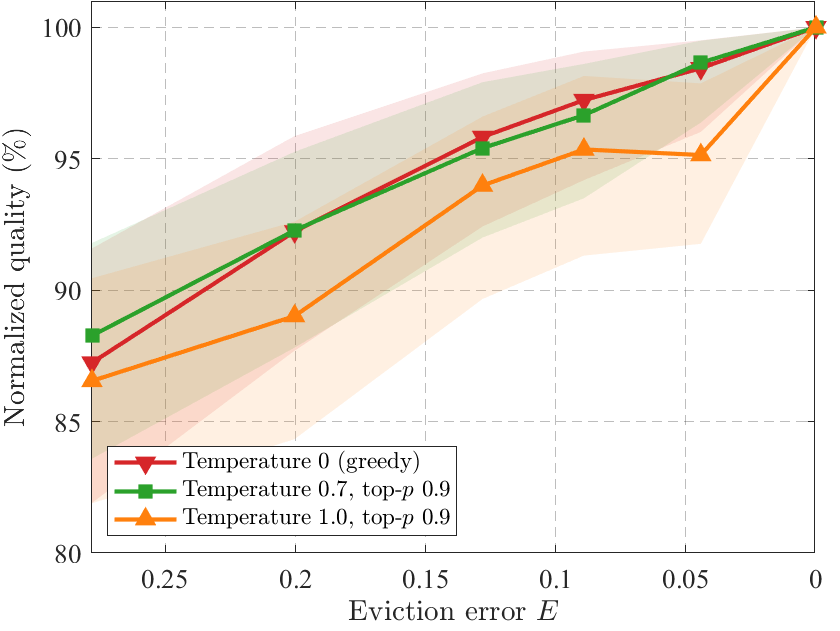}
    \vspace{-0.5cm}
    \caption{Normalized quality vs.\ $E_{\mathrm{att}}$ under greedy decoding and stochastic decoding with temperature $0.7$ and $1.0$ and top-$p$ $0.9$ (Llama-3.1-8B, 210 samples, $k = n$). Each curve is the average over the five task categories and three seeds. Bands show 95\% confidence intervals.}
    \label{fig:sampling}
\end{figure}
}

\begin{figure*}[t]
    \centering
    \subfloat[Delay vs.\ $C$ {for} Llama-3.1-8B.]{%
        \includegraphics[width=0.32\textwidth]{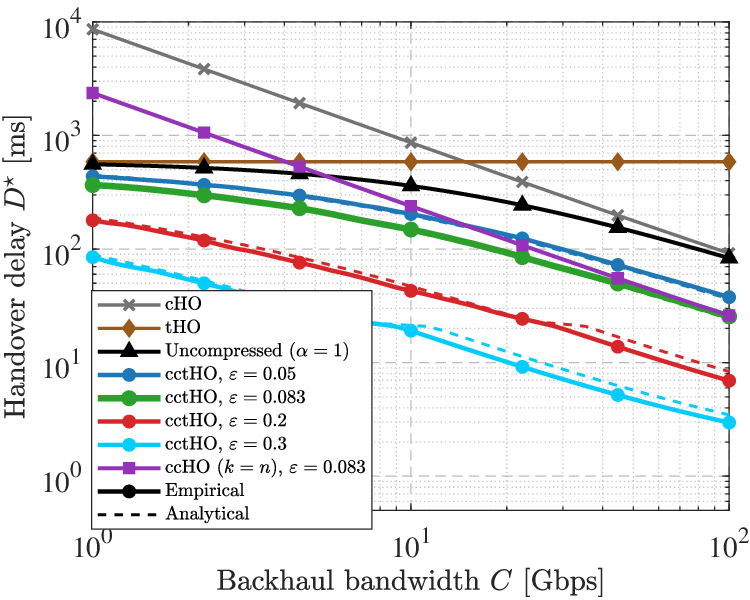}%
        \label{fig:delay_8B}}\hfill
    \subfloat[Delay vs.\ $C$ {for} Llama-3.1-70B.]{%
        \includegraphics[width=0.32\textwidth]{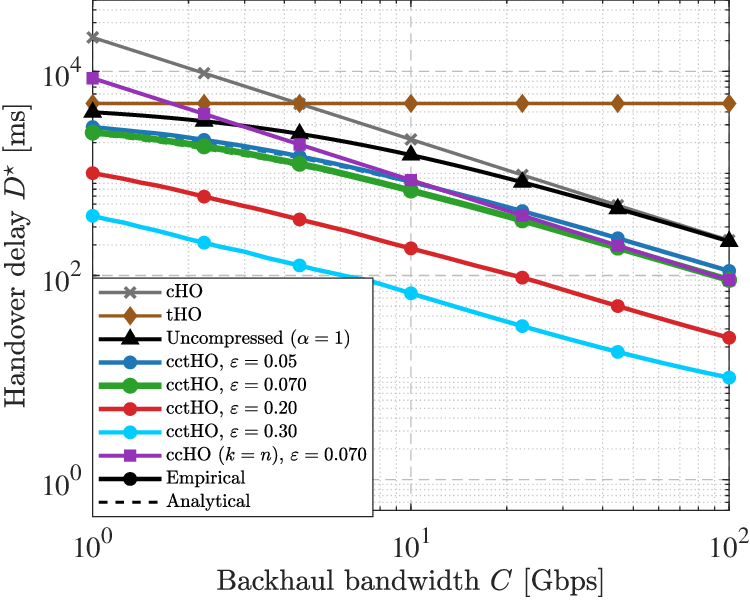}%
        \label{fig:delay_70B}}\hfill
    \subfloat[Required $C$ vs.\ $D_{\mathrm{target}}$ {for} Llama-3.1-8B.]{%
        \includegraphics[width=0.32\textwidth]{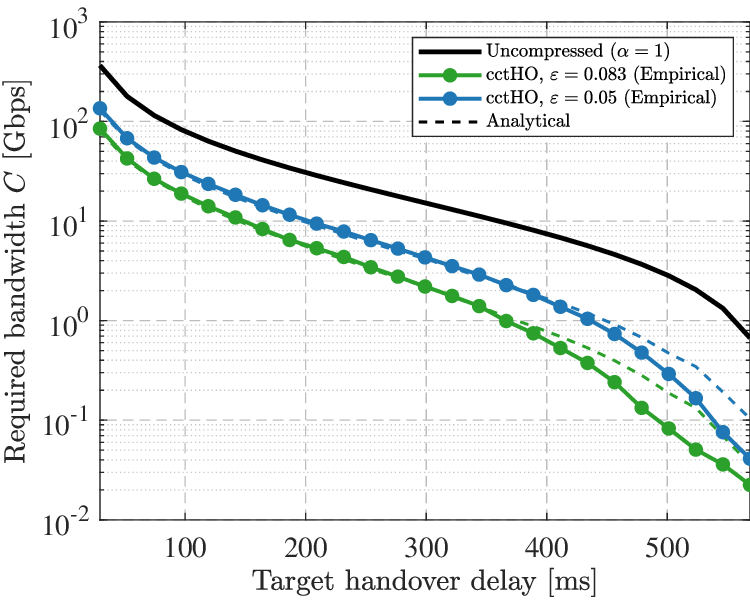}%
        \label{fig:required_C_8B}}
    \caption{{Handover delay and required bandwidth with the measured delay-model parameters at $n = 8{,}192$. (a)~Median delay vs.\ backhaul bandwidth $C$ for Llama-3.1-8B. (b)~Median delay vs.\ $C$ for Llama-3.1-70B. Solid lines show {the solution of Algorithm~\ref{alg:exact} for each request}, dashed lines show the approximate model, and thick lines mark $\varepsilon = 0.083$ in (a) and $\varepsilon = 0.070$ in (b). (c)~Required bandwidth to achieve a target handover delay $D_{\mathrm{target}}$ for the uncompressed ($\alpha = 1$) and \cctho{} schemes at $\varepsilon = 0.083$ and $0.05$ for Llama-3.1-8B.}}
    \label{fig:delay}
\end{figure*}

\begin{figure*}[t]
    \centering
    \subfloat[Full cache ($n=22$).]{%
        \includegraphics[width=0.32\textwidth]{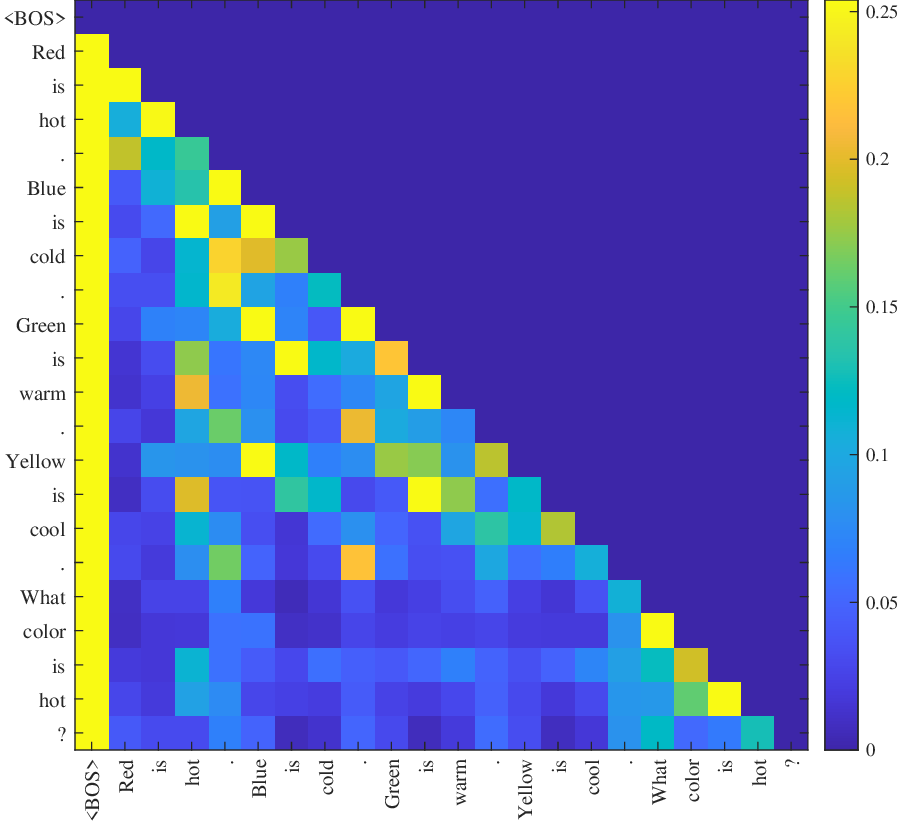}%
        \label{fig:heatmap_full}}\hfill
    \subfloat[\cctho{} ($\alpha=0.7$).]{%
        \includegraphics[width=0.32\textwidth]{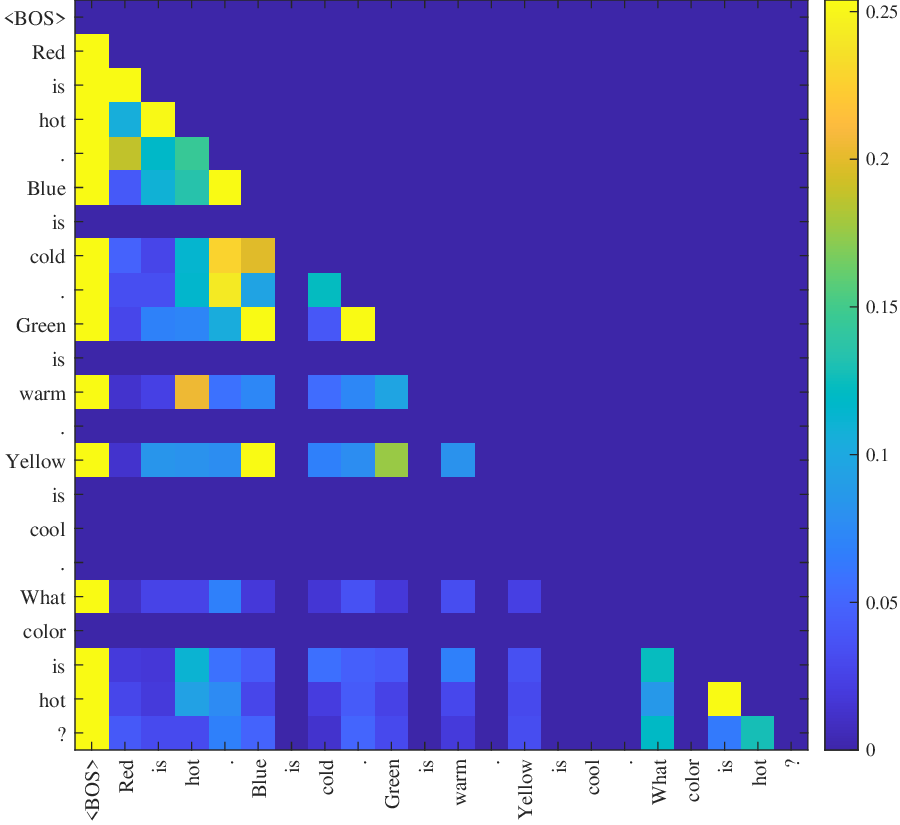}%
        \label{fig:heatmap_ours}}\hfill
    \subfloat[Random ($\alpha=0.7$).]{%
        \includegraphics[width=0.32\textwidth]{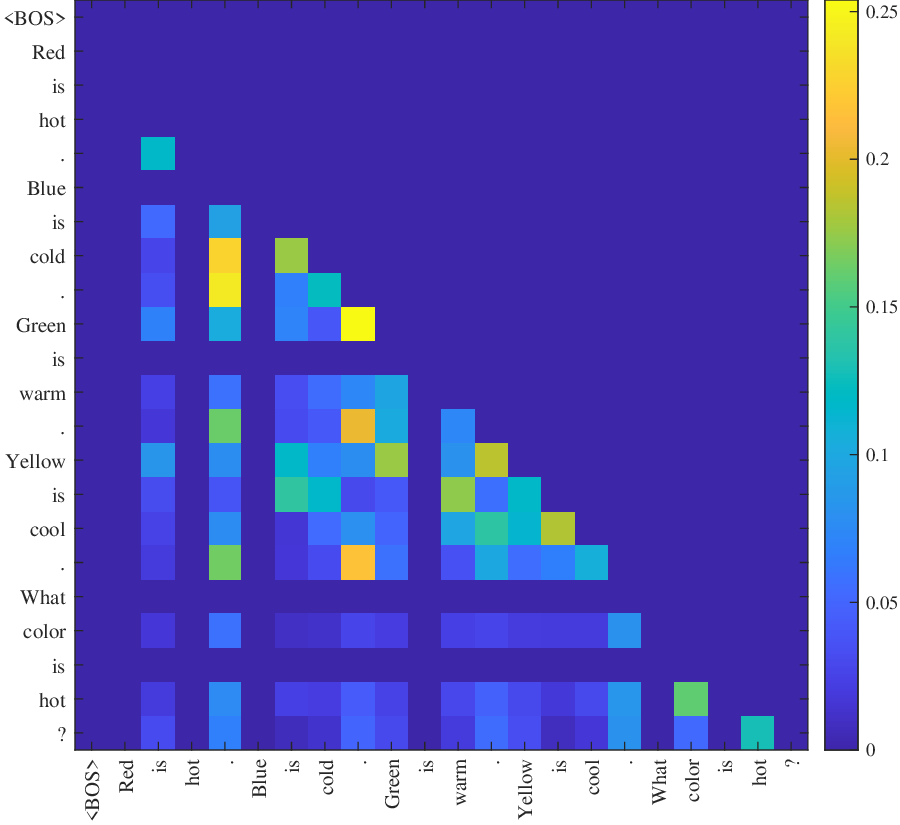}%
        \label{fig:heatmap_random}}
    \caption{Attention heatmap (last-token query) at $\alpha=0.7$. \cctho{} {keeps the high-attention columns} ($E_{\mathrm{att}}=0.111$, $n = 22,$ Llama-3.1-8B), whereas random eviction {changes the attention pattern} ($E_{\mathrm{att}}=0.688$, $6.2\times$ higher).}
    \label{fig:attention_heatmap}
\end{figure*}

{
\begin{table}[t]
    \centering
    \caption{Measured delay-model parameters on NVIDIA A100-SXM4-80GB GPUs with BF16 and batch size 1. $T_p(m) = t_0 + m/P$ is fitted for each model and context length $n$, and $T_{\mathrm{asm}}$ is a linear function of $m$ prefilled and $q$ received tokens, given in thousands.}
    \label{tab:prefill}
    \footnotesize
    \setlength{\tabcolsep}{4pt}
    \begin{tabular}{lcccc}
        \toprule
        Model & $n$ & $t_0$ [ms] & $P$ [tok/s] & $T_{\mathrm{asm}}$ [ms] \\
        \midrule
          & {1{,}024} & 22.1 & 19{,}128 & \multirow{3}{*}{$1.07 + 0.76m + 0.59q$} \\
        Llama-3.1-8B     & {4{,}096} & 20.1 & 15{,}340 & \\
                      & {8{,}192} & 19.4 & 14{,}450 & \\
        \midrule
         & {1{,}024} & 92.9 & 1{,}974 & \multirow{3}{*}{$3.58 + 0.74m + 0.37q$} \\
        Llama-3.1-70B    & {4{,}096} & 87.1 & 1{,}779 & \\
                      & {8{,}192} & 84.8 & 1{,}719 & \\
        \bottomrule
    \end{tabular}
\end{table}
}

\subsection{\texorpdfstring{{Quality Versus Importance Retention}}{Quality Versus Importance Retention}}

Fig.~\ref{fig:eatt_quality} plots the retention ratio $\alpha$ against downstream quality for each task category.
Within every task family the relationship is monotone{, and a higher $\alpha$ yields a higher quality}{, so within a task the eviction error orders configurations by quality}.
{The vertical spread across tasks at the same $\alpha$ shows that the quality depends on the task. 
A measure computed from the cache alone does not capture this dependence.
This supports using $E_{\mathrm{att}}$ as the quality measure in {(P1)}. The mapping from $E_{\mathrm{att}}$ to $Q$ depends on the task.}

Fig.~\ref{fig:quality} presents the same data with $E_{\mathrm{att}}$ on the x-axis, {which shows the relationship between quality and error used in the constraint.
The sensitivity differs across tasks. The $E_{\mathrm{att}}$ at which the normalized quality reaches 95\% is $0.083$ for Code, $0.124$ for Summarization, $0.191$ for Multi-Document QA, $0.333$ for Single-Document QA, and $0.334$ for Few-Shot.
The vertical line marks the smallest of these thresholds, $\varepsilon = 0.083$, which we use as the reference tolerance. To show the cost of this choice, we compare it with $\varepsilon = 0.213$, the average of the five thresholds. With $\varepsilon = 0.213$, the quality of Code and Summarization drops to $0.81$ and $0.86$. With $\varepsilon = 0.083$, every task keeps $0.95$ or more, and the delay is 3.5 to 5.0$\times$ longer than with $\varepsilon = 0.213$, as listed in Table~\ref{tab:eps_policy}. At $n = {8{,}192}$ and $C = 50$~Gbps, \cctho{} with $\varepsilon = 0.083$ is $3.14\times$ faster than uncompressed transfer, $3.91\times$ faster than \cho{}, and $12.9\times$ faster than \tho{}, as shown in Section~\ref{sec:handover_delay}. The task dependence of the tolerable error is} consistent with the results reported in \cite{sparse_frontier}.

{We set the tolerance of Llama-3.1-70B by the same rule. We run the policy of each model with $\varepsilon \in \{0.02, 0.03, \ldots, 0.07, 0.083\}$ and measure the normalized quality of each task category. For Llama-3.1-8B, all five categories keep $0.95$ or more at every value, so the tolerance stays at $0.083$. For Llama-3.1-70B, all five categories keep $0.95$ or more up to $\varepsilon = 0.07$. At $\varepsilon = 0.083$, the quality of Single-Document QA is $0.939$. We therefore use $\varepsilon = 0.070$ for Llama-3.1-70B. At this value, the normalized quality of the five categories is between $0.961$ and $1.000$.}

{Fig.~\ref{fig:sampling} shows the measurement of Fig.~\ref{fig:quality} repeated with stochastic decoding on the same 210 samples. Averaged over the tasks, the normalized quality at temperature $0.7$ stays within $0.011$ of the greedy quality at every $E_{\mathrm{att}}$. At temperature $1.0$, it is at most $0.033$ lower. At $E_{\mathrm{att}}$ of about $0.04$, $0.13$, and $0.28$, which correspond to $\alpha = 0.5$, $0.2$, and $0.05$, the quality is $0.984$, $0.958$, and $0.872$ for greedy decoding, $0.987$, $0.954$, and $0.883$ at temperature $0.7$, and $0.951$, $0.940$, and $0.865$ at temperature $1.0$. All three decrease with $E_{\mathrm{att}}$ in the same way, and their 95\% confidence intervals overlap. For each task, the greedy quality lies within the confidence interval of the quality with stochastic decoding in 58 of 60 combinations of task, temperature, and $\alpha$, and no difference is statistically significant after correcting for the ten comparisons. The smallest corrected $p$-value is $0.081$.}

{
\begin{table}[t]
    \centering
    \caption{Normalized quality and median handover delay with $\varepsilon$ set to the smallest and the average of the five per-task thresholds (Llama-3.1-8B, $n = {8{,}192}$, $C = 50$~Gbps, measured delay-model parameters, Algorithm~\ref{alg:exact}).}
    \label{tab:eps_policy}
    \footnotesize
    \begin{tabular}{lcccc}
        \toprule
        & \multicolumn{2}{c}{$\varepsilon = 0.083$ (minimum)} & \multicolumn{2}{c}{$\varepsilon = 0.213$ (average)} \\
        Task & Quality & Delay [ms] & Quality & Delay [ms] \\
        \midrule
        Multi-Doc QA  & 0.977 & 45.4 & 0.929 & 11.8 \\
        Single-Doc QA & 0.988 & 51.4 & 0.997 & 13.5 \\
        Few-Shot      & 1.000 & 31.7 & 1.000 & 7.38 \\
        Summarization & 0.976 & 47.0 & 0.855 & 9.33 \\
        Code          & 0.950 & 44.7 & 0.813 & 12.7 \\
        \bottomrule
    \end{tabular}
\end{table}
}

\subsection{Handover Delay}
\label{sec:handover_delay}

{Fig.~\ref{fig:delay} shows the delay for backhaul bandwidth $C$ from 1 to 100~Gbps at context length $n=8192$ for both model sizes. The delay of each request is computed from its measured attention scores.
For the 8B model, Fig.~\ref{fig:delay_8B} shows that \cho{} has the longest delay at low $C$, while \tho{} stays at $T_p(n) = 586$~ms.
At $C = 50$~Gbps and $\varepsilon = 0.083$, the median delay of \cctho{} is $45.3$~ms, with 38.0~ms and 50.2~ms at the 25th and 75th percentiles, $\alpha^\star = 0.26$, and $k^\star/n = 0.96$. Uncompressed transfer, \cho{}, and \tho{} take 142~ms, 177~ms, and 586~ms. The delay of \cctho{} is thus $3.14\times$, $3.91\times$, and $12.9\times$ shorter than these three schemes.
For $C$ from 1 to 100~Gbps, \cctho{} is 1.5 to 3.3$\times$ faster than uncompressed transfer, 3.6 to 23$\times$ faster than \cho{}, and 1.6 to 23$\times$ faster than \tho{}.

At low $C$, the transfer is slow, so the target \ac{BS} recovers most of the context by prefill. Uncompressed transfer then has the shortest delay among the baselines, because it splits the context between prefill and transfer. At high $C$, the transfer time is short compared with the prefill time. \ccho{} then has the shortest delay among the baselines, because it transfers the whole context with compression. The gain of \cctho{} over the fastest baseline is largest at $C$ between 3 and 10~Gbps, where it is 1.6 to 2.1$\times$. At high $C$ and short contexts, the whole compressed cache can be transmitted within $t_0$, so $k^\star = n$ and \cctho{} is the same as \ccho{}. For all tested $C$ and $n$, \cctho{} is not slower than any baseline.

For the 70B model in Fig.~\ref{fig:delay_70B}, the larger cache size of $s = 328$~KB and the slower prefill, $t_0 = 84.8$~ms and $P = 1{,}719$~tok/s at $n = {8{,}192}$, make \tho{} the slowest method at 4.85~s. At $C = 50$~Gbps and $\varepsilon = 0.070$, \cctho{} takes $169.0$~ms, which is $2.41\times$, $2.57\times$, and $28.7\times$ shorter than uncompressed transfer, \cho{}, and \tho{}. Because prefill is slow, \ccho{} has the shortest delay among the baselines from $C \approx 3$~Gbps.
The 70B importance is less concentrated outside position~0 than that of the 8B model, so the same $\varepsilon$ requires a larger $\alpha$. At $\varepsilon = 0.083$ and $n = {8{,}192}$, compression-only transfer needs $\alpha = 0.346$ for 70B and $0.275$ for 8B. At $\varepsilon = 0.070$, the 70B model needs $\alpha = 0.399$.

Fig.~\ref{fig:required_C_8B} shows the bandwidth required to achieve a target handover delay $D_{\mathrm{target}}$. The result agrees with Corollary~\ref{cor:tol_driven}. For targets from 30 to 280~ms, \cctho{} requires 4.2 to 6.4$\times$ less bandwidth than the uncompressed scheme at $\varepsilon = 0.083$, and the saving grows as $\varepsilon$ increases.

To check that the delay is the larger of the prefill time and the reception time, as assumed in~\eqref{eq:delay_general}, we run the prefix prefill and the reception of the selected suffix KV entries at the same time on one GPU server acting as the target BS. We use Llama-3.1-8B at $n = {4{,}096}$ and {8{,}192} and $C \in \{10, 50\}$~Gbps with 20 repetitions. Because a second server with a physical backhaul link is not available, the reception is reproduced by copying the KV entries from the CPU memory to the GPU at a rate limited to $C$, in parallel with the prefill. The prefill slows down by 0\% to 5\%, and the copy is not slowed down. The time until both the prefill and the reception finish is therefore 1.00 to 1.05$\times$ the larger of the two times measured separately. From the start of the prefill and the reception to the end of the cache assembly, the delay model~\eqref{eq:delay_general} predicts the measured time within 0.89 to 1.16$\times$, and within 0.89 to 1.07$\times$ at the splits selected by Algorithm~\ref{alg:exact}. Without $t_0$ and $T_{\mathrm{asm}}$, the model underestimates the delay of short prefixes by up to $2.2\times$.}

Fig.~\ref{fig:attention_heatmap} provides a qualitative comparison of eviction strategies on a sample context {whose original text is} ``\texttt{Red is hot. Blue is cold. Green is warm. Yellow is cool. What color is hot?}''{.}
The full attention heatmap in Fig.~\ref{fig:heatmap_full} shows that only a few token positions carry high attention weight, {such as} the task-relevant keywords ``\texttt{Red},'' ``\texttt{hot},'' and the query tokens.
After eviction at $\alpha=0.7$, \cctho{} in Fig.~\ref{fig:heatmap_ours} retains 15 tokens{, ``\texttt{Red is hot . Blue cold . Green warm Yellow What is hot ?}''}
The attention pattern over retained tokens {is close to} the full-cache heatmap {with $E_{\mathrm{att}} = 0.111$, and the evicted positions appear as near-zero columns shown in blue}.

{In contrast, random eviction in Fig.~\ref{fig:heatmap_random} yields ``\texttt{is . is cold . Green warm . Yellow is cool . color hot ?}'' with $E_{\mathrm{att}} = 0.688$, which is $6.2\times$ higher. The query token ``\texttt{What}'' and the phrase ``\texttt{Red is hot}'' are removed, and the retained tokens contain four periods, four ``\texttt{is}'' tokens, and only two color words, so the question cannot be answered from them.
At the same compression ratio, the cache kept by \cctho{} still contains the answer, whereas the cache kept by random eviction does not.}

\begin{figure*}[t]
    \centering
    \subfloat[Multi-doc QA.]{%
        \includegraphics[width=0.32\textwidth]{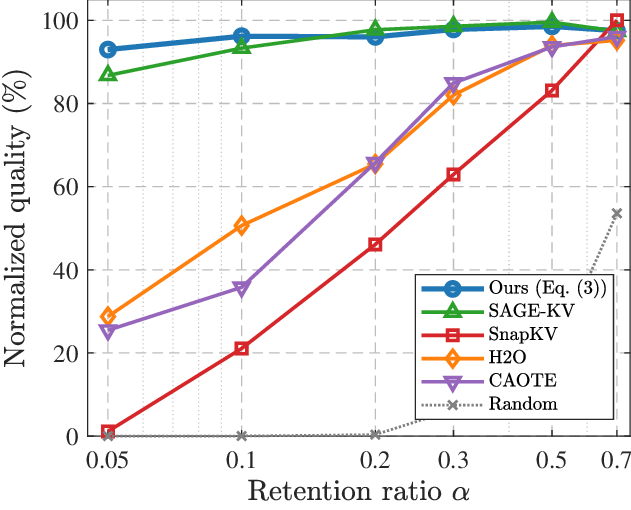}%
        \label{fig:evict_multidoc}}\hfill
    \subfloat[Few-shot.]{%
        \includegraphics[width=0.32\textwidth]{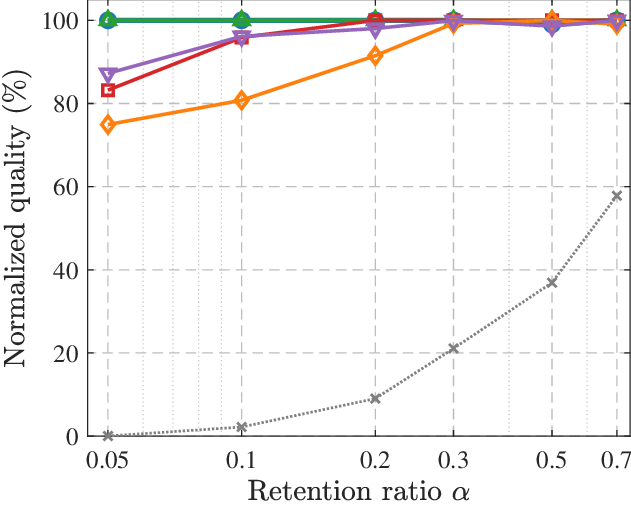}%
        \label{fig:evict_fewshot}}\hfill
    \subfloat[Code.]{%
        \includegraphics[width=0.32\textwidth]{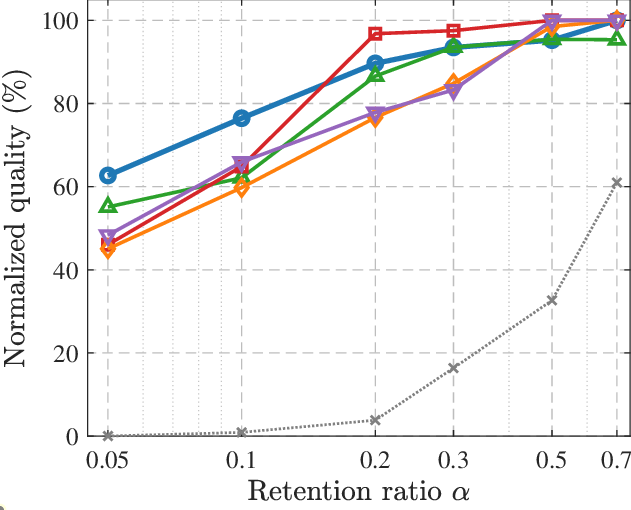}%
        \label{fig:evict_code}}
    \caption{Normalized quality vs.\ retention ratio $\alpha$ for {six token-selection rules} on Llama-3.1-8B ($n{\le}1024$, LongBench). Full cache transfer ($k=n$) is applied. {All rules keep the same number of tokens and use the same rule to combine their per-head scores into one score per token, as described in Section~\ref{sec:handover_delay}. The proposed selection in~\eqref{eq:importance} has the highest quality averaged over $\alpha$, and the difference is largest at small $\alpha$.}}
    \label{fig:eviction_comparison}
\end{figure*}

{Fig.~\ref{fig:eviction_comparison} compares the proposed selection with SnapKV~\cite{snapkv}, SAGE-KV~\cite{sagekv}, CAOTE~\cite{caote}, H2O~\cite{h2o}, and random eviction on three LongBench task categories. Some of these methods select tokens separately for each attention head in their original form. The transferred unit in \cctho{} is the full KV entry of a token, so every method must select whole tokens. For a fair comparison, we therefore apply two common rules to all methods. All methods keep the same number of tokens $q = \lceil \alpha n \rceil$. All methods also convert their per-head scores to one score per token by the maximum over query heads and the mean over layers. Apart from these two rules, each method follows the standard setting of its original paper. H2O keeps the $q/2$ tokens with the largest attention summed over all query positions and the $q/2$ most recent tokens. SnapKV always keeps the last 32 prompt tokens and scores each other token by the attention it receives from them. It then smooths the scores over 7 neighboring tokens and keeps the tokens with the highest scores. SAGE-KV keeps the first $q/4$ and the last $q/4$ tokens and fills the rest by last-token attention. CAOTE adjusts the H2O scores by how much removing each token changes the attention output, and we re-implement it from its paper. Random eviction keeps $q$ tokens chosen at random.

Averaged over $\alpha \in \{0.05, 0.1, 0.2, 0.3, 0.5, 0.7\}$ and 130 samples, the normalized quality is $0.960$ for the proposed selection, $0.947$ for SAGE-KV, $0.828$ for CAOTE, $0.807$ for H2O, $0.791$ for SnapKV, and $0.18$ for random eviction. The proposed selection has a higher quality than H2O, SnapKV, and CAOTE. These differences are statistically significant after correcting for the number of comparisons. No other method has a higher quality than the proposed selection by a statistically significant margin.
The difference is largest at $\alpha = 0.05$. At this ratio, the proposed selection keeps $0.90$ of the full-cache quality, SAGE-KV keeps $0.86$, and H2O, SnapKV, and CAOTE keep $0.47$ to $0.58$. For $\alpha \ge 0.5$, all methods exceed $0.94$.

SAGE-KV also ranks the middle tokens by last-token attention. Its selection overlaps with ours by 75\% to 92\%. In Figs.~\ref{fig:evict_multidoc} and~\ref{fig:evict_fewshot}, SAGE-KV is not statistically different from ours on Multi-Document QA and Few-Shot. The remaining difference comes from the fixed shares that SAGE-KV reserves for the first and the most recent tokens. In Fig.~\ref{fig:evict_code}, SnapKV is slightly higher than ours on Code at $\alpha = 0.2$ and $0.3$, but the difference over all $\alpha$ together is not statistically significant with $p = 0.40$.
This comparison concerns the scoring rule at $k = n$. The optimal split $k^\star$ applies in the same way to any scoring rule.
In all three task categories, the proposed selection has the highest quality averaged over $\alpha$, tied with SAGE-KV on Few-Shot.}

\subsection{\texorpdfstring{{Trade-off Between Delay and Quality}}{Trade-off Between Delay and Quality}}

\begin{figure}[t]
    \centering
    \includegraphics[width=\columnwidth]{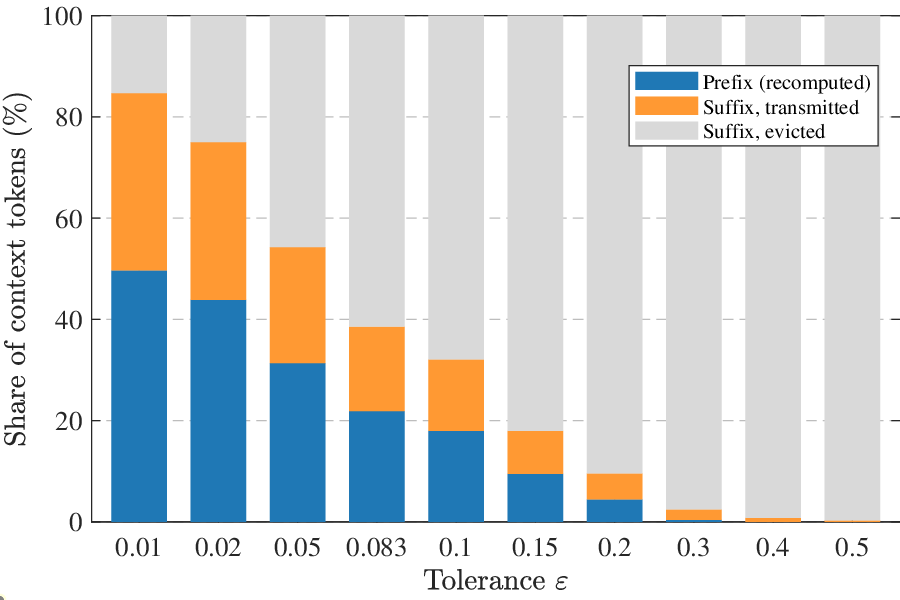}
    \caption{Token occupancy decomposition vs.\ quality tolerance $\varepsilon$ for {Llama-3.1-8B ($n=8192$, $C=10$~Gbps, measured delay-model parameters, mean over requests of {the solution of Algorithm~\ref{alg:exact} for each request})}. As $\varepsilon$ increases, the prefix shrinks and the evicted fraction grows, {as stated in} Corollary~\ref{cor:tol_driven}.}
    \label{fig:occupancy}
\end{figure}

Fig.~\ref{fig:occupancy} decomposes the token occupancy as $\varepsilon$ varies, {which illustrates} Corollary~\ref{cor:tol_driven}.
{For Llama-3.1-8B at $n = {8{,}192}$ and $C = 10$~Gbps and at $\varepsilon = 0.05$, the prefix covers 31\% of all tokens, 23\% are transmitted, and 46\% are evicted, with $\alpha^{\star} \approx 0.34$. At the reference $\varepsilon = 0.083$, the shares are 22\%, 17\%, and 61\%. At $\varepsilon = 0.30$, the prefix becomes almost empty, $k^\star = n$ for 57\% of the requests, and 98\% of the tokens are evicted.
At $\varepsilon = 0.083$, 61\% of the context tokens are evicted while at most 8.3\% of the importance is lost. The transmitted share shrinks together with the prefix. The optimum therefore both enlarges the suffix and compresses it more.}

\begin{figure*}[t]
    \centering
    \subfloat[$C=1$~Gbps.]{%
        \includegraphics[width=\columnwidth]{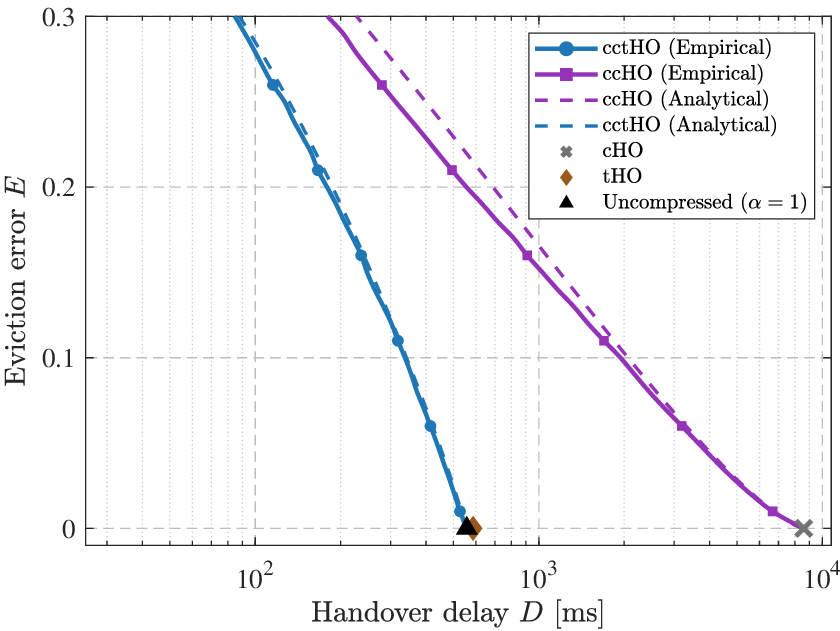}%
        \label{fig:pareto_1g}}
    \subfloat[{$C=10$~Gbps.}]{%
        \includegraphics[width=\columnwidth]{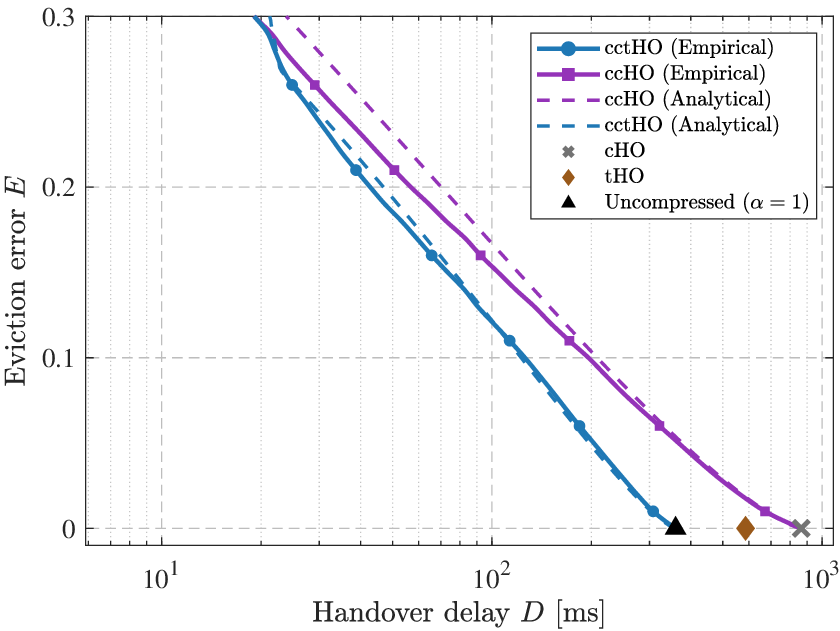}%
        \label{fig:pareto_50g}}
    \caption{$(D, E_{\mathrm{att}})$ Pareto frontier for {Llama-3.1-8B ($n=8192$, measured delay-model parameters)} at two backhaul bandwidths. {Solid lines show {the solution of Algorithm~\ref{alg:exact} for each request}, as the median over requests, for \cctho{} and \ccho{} with $\varepsilon$ from $0.01$ to $0.40$. Dashed lines show the analysis with the approximate model. Each curve starts at $E_{\mathrm{att}} = 0$ from its uncompressed counterpart ($\alpha = 1$), and \cho{}, \tho{}, and uncompressed transfer are shown at $E_{\mathrm{att}} = 0$. At $C = 10$~Gbps, \cctho{} becomes the same as \ccho{} for large $E_{\mathrm{att}}$, where compression-only transfer is optimal.}}
    \label{fig:pareto}
\end{figure*}

Fig.~\ref{fig:pareto} shows the Pareto frontier in the {plane of delay and error} for {Llama-3.1-8B} at two representative bandwidths.
{At $C=1$~Gbps in Fig.~\ref{fig:pareto_1g}, transfer takes long. \cho{} takes 8.6~s, and \ccho{} takes 2.5~s at $\varepsilon = 0.083$. \cctho{} therefore keeps most of the context in the prefix, with $k^\star/n = 0.40$ at $\varepsilon = 0.083$. Its delay decreases with $E_{\mathrm{att}}$ from 557~ms at $E_{\mathrm{att}} = 0$, which is uncompressed transfer, to 366~ms at $\varepsilon = 0.083$ and 179~ms at $\varepsilon = 0.20$. This delay is below the 586~ms of \tho{} for every $\varepsilon$.
At $C=10$~Gbps in Fig.~\ref{fig:pareto_50g}, uncompressed transfer takes 360~ms. With $\varepsilon = 0.083$, \cctho{} takes 148~ms, which is $2.4\times$ lower than uncompressed transfer and $1.6\times$ lower than \ccho{}.
As $E_{\mathrm{att}}$ grows further, the prefix becomes empty, and \cctho{} becomes the same as \ccho{} for $E_{\mathrm{att}} \gtrsim 0.29$.
At $C = 1$~Gbps, compression mainly allows a longer suffix while prefill still covers 60\% of the context. At $C = 10$~Gbps, the gain over uncompressed transfer is larger. The optimum then approaches compression-only transfer.}

\subsection{Prefill Throughput Sensitivity}

\begin{figure}[t]
    \centering
    \includegraphics[width=\columnwidth]{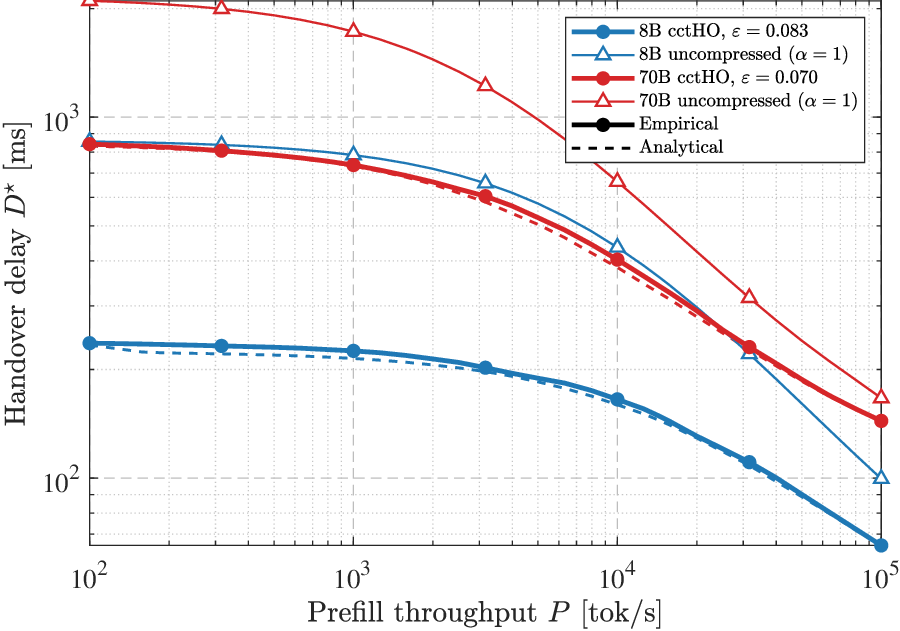}
    \caption{Handover delay vs.\ prefill throughput $P$ for Llama-3.1-8B and 70B ($n = 8192$, {$C = 10$~Gbps, $\varepsilon = 0.083$ for 8B and $0.070$ for 70B). Solid lines show {the solution of Algorithm~\ref{alg:exact} for each request} computed from the measured attention scores, as the median over requests. Dashed lines show the analysis with the approximate model fitted to each model, and thin lines with triangles show uncompressed transfer ($\alpha = 1$). Only $P$ is varied, $t_0$ and $T_{\mathrm{asm}}$ stay at their measured values, and the vertical lines mark the measured $P$ of each model.}}
    \label{fig:p_sweep}
\end{figure}

Fig.~\ref{fig:p_sweep} {shows the delay for} prefill throughput $P$ from $10^2$ to $10^5$~tok/s for both models at {$C = 10$~Gbps, with $\varepsilon = 0.083$ for 8B and $\varepsilon = 0.070$ for 70B.
At the measured $P$, the median delay of \cctho{} for Llama-3.1-8B is 148~ms, compared with 360~ms for uncompressed transfer and 586~ms for \tho{}. For Llama-3.1-70B, the median delay of \cctho{} is 679~ms, compared with 1{,}514~ms and 4{,}849~ms.

At low $P$, \tho{} is the slowest method. Prefill contributes little at low $P$. The \cctho{} scheme then approaches \ccho{} with $k^\star/n \to 1$, and uncompressed transfer approaches \cho{}. The difference between them is the gain from compression alone.
\cctho{} is faster than uncompressed transfer for all tested $P$. At $P = 10^5$~tok/s, \cctho{} takes 65~ms and uncompressed transfer takes 100~ms for the 8B model, and the two take 144~ms and 167~ms for the 70B model.
At the same $P$, the 70B model has a higher delay than the 8B model because its per-token cache is $2.5\times$ larger and its fixed prefill cost $t_0$ is larger.
The gain of \cctho{} over the best baseline is largest when the prefill time and the transfer time are comparable. It is about 2.0$\times$ for the 8B model at $P$ between 25{,}000 and 32{,}000~tok/s and about 1.8$\times$ for the 70B model at $P$ of about 6{,}300~tok/s.}

\subsection{Discussion}
\label{sec:discussion}

\subsubsection{Relation to KV Cache Compression}
The eviction error $E_{\mathrm{att}}$~\eqref{eq:Eatt} and the optimal solution in Section~\ref{sec:sctho} are derived for attention-based token eviction, but the delay model~\eqref{eq:delay_general} applies to quantization, pruning, or hybrid strategies without modification.

\subsubsection{Quality Surrogate and Its Limits}
The eviction error $E_{\mathrm{att}}$ in~\eqref{eq:Eatt} makes joint optimization tractable by abstracting over the task-dependent quality function $Q${. The eviction error is a surrogate of the quality and not the quality itself. The mapping from $E_{\mathrm{att}}$ to $Q$ depends on the task, and no closed form is known for it.
Speculative prefill~\cite{specprefill} faces the same problem. To our knowledge, our formulation is the first that minimizes the handover delay under a constraint on the eviction error of the cache. An analytical relation between $E_{\mathrm{att}}$ and $Q$ is not yet available.
Within each task, the quality decreases as $E_{\mathrm{att}}$ increases. This supports using $E_{\mathrm{att}}$ as a surrogate within a task but not across tasks.}

\subsubsection{Model-Size Scaling and GQA Effects}
The bandwidth threshold $C_j^{\min} \propto \alpha^\star \cdot s \cdot P$~\eqref{eq:bw_threshold} scales with the product of per-token KV cache size $s$ and prefill throughput $P$.
{This product can decrease with model size when \ac{GQA} is used.
Both Llama-3.1-8B and Llama-3.1-70B keep $H = 8$ KV heads, so the per-token size grows only with the layer count, from $s = 131{,}072$~bytes with $L = 32$ to $327{,}680$~bytes with $L = 80$, whereas the measured prefill throughput drops from ${14{,}450}$ to ${1{,}719}$~tok/s at $n = {8{,}192}$.
The $sP$ product for 70B is therefore about $3.4\times$ smaller than for 8B, $4.5$ versus $15.2$~Gbps, which makes the bandwidth threshold lower for the larger model. Consistent with this, \ccho{} has the shortest delay among the baselines from about 3~Gbps for 70B and from about 10~Gbps for 8B, as shown in Section~\ref{sec:handover_delay}.
Models with \ac{GQA} therefore benefit from compressed handover at a lower backhaul bandwidth. Models with fewer KV heads, such as multi-query attention~\cite{mqa}, have a smaller $s$ and therefore a lower bandwidth threshold.}

\subsubsection{Extensions}
{The framework can be extended in three ways.}
Firstly, per-layer adaptive $\alpha${, as in PyramidKV \cite{pyramidkv},} can be incorporated by defining layer-wise $E_{\mathrm{att}}^{(\ell)}$ and replacing the scalar constraint with a vector constraint, while preserving the {(P1)} structure.
Secondly, successive sparse handovers may compound quality loss across turns, but this can be bounded by periodic full-cache snapshots or $E_{\mathrm{att}}$-triggered refreshes.
Thirdly, the bandwidth threshold~\eqref{eq:bw_threshold} can be combined with CacheGen's tensor encoding~\cite{cachegen} to {compress the cache in two stages}{. $E_{\mathrm{att}}$ selects the entries to transfer, and CacheGen compresses their encoding.}

\subsubsection{Limitations}
{Answer quality is measured on Llama-3.1-8B and Llama-3.1-70B at contexts of up to {1{,}024} tokens. The tolerance of Llama-3.1-70B has a small margin. The lowest quality over the five categories is $0.961$ at $\varepsilon = 0.070$ and $0.939$ at $\varepsilon = 0.083$. Each category has 29 to 50 samples, and the 95\% confidence intervals of all categories include $0.95$ at both values. Values of $\varepsilon$ between $0.07$ and $0.083$ are not tested.
The choice of $\varepsilon$ relies on answer quality measured after decoding on our benchmark. With a quantity that predicts the answer quality before decoding, $\varepsilon$ can be adapted to each request. An analytical link between $E_{\mathrm{att}}$ and the answer quality can serve the same purpose. We leave both to future work.
The concurrency of KV-cache reception and prefill is measured on a single node with the reception reproduced by a rate-limited copy from the CPU memory to the GPU. A two-node measurement over a physical backhaul link remains future work.
While the relationship between $E_{\mathrm{att}}$ and $Q$ is monotonic within task families, it has no common functional form and should be interpreted as empirical.}

\section{Conclusion}
\label{sec:conclusion}

{We propose importance-aware KV cache compression for edge LLM handover. The method uses the attention scores at the source \ac{BS} to transfer only the most important cache entries.}
{The retention ratio $\alpha < 1$ couples delay to generation quality. We formulate the compressed handover as a joint optimization with the eviction error $E_{\mathrm{att}}$ as a quality surrogate. We solve this problem for each request by a bisection search. To analyze the optimal split and retention ratio, we fit an eviction-error model to the measured attention scores of each LLM.}
{The framework explains why the prefilled part must be a contiguous prefix and gives the minimum backhaul bandwidth for a given quality target and speedup.}

{We evaluate the method with delay-model parameters measured on A100 GPUs and with measured attention scores. For each model, we use the largest tolerance that keeps all five LongBench task categories at 95\% or more of the full-cache quality. This tolerance is $0.083$ for Llama-3.1-8B and $0.070$ for Llama-3.1-70B. At $n = {8{,}192}$ and $C = 50$~Gbps, \cctho{} reduces the handover delay to 45.3~ms for Llama-3.1-8B and 169.0~ms for Llama-3.1-70B. These delays are $3.14\times$ and $2.41\times$ shorter than those of uncompressed cache-token handover. For bandwidths from 1 to 100~Gbps, \cctho{} is not slower than any baseline. Its token selection attains a higher quality than H2O, SnapKV, and CAOTE under the same retention. The relationship between $E_{\mathrm{att}}$ and quality under stochastic decoding is close to that under greedy decoding.}
Future work includes combining token eviction with KV cache quantization to {use} both dimensions of compression, extending the framework to layer-wise differentiated retention ratios that reflect heterogeneous attention patterns across transformer layers.

\bibliographystyle{IEEEtran}
\bibliography{ref_v3}

@string{twireless="IEEE Trans. Wireless Commun."}

@inproceedings{specprefill,
  author    = {Liu, Jingyu and Chen, Beidi and Zhang, Ce},
  title     = {Speculative Prefill: Turbocharging {TTFT} with Lightweight and Training-Free Token Importance Estimation},
  booktitle = {Proc. Int. Conf. Mach. Learn. (ICML)},
  month     = jul,
  year      = {2025},
  pages     = {38188--38209}
}

@article{ctho,
  author  = {Lee, Seunghun and Park, Jihong and Zheng, Ce and Park, Hyuncheol},
  title   = {Low-Latency Edge {LLM} Handover via Joint {KV} Cache Transfer and Token Prefill},
  journal = {arXiv preprint arXiv:2603.28018},
  month   = mar,
  year    = {2026}
}

@inproceedings{gqa,
  author    = {Ainslie, Joshua and Lee-Thorp, James and de Jong, Michiel and Zemlyanskiy, Yury and Lebron, Federico and Sanghai, Sumit},
  title     = {{GQA}: Training Generalized Multi-Query Transformer Models from Multi-Head Checkpoints},
  booktitle = {Proc. Conf. Empirical Methods Natural Lang. Process. (EMNLP)},
  month     = dec,
  year      = {2023},
  pages     = {4895--4901}
}

@inproceedings{h2o,
  author    = {Zhang, Zhenyu and Sheng, Ying and Zhou, Tianyi and Chen, Tianlong and Zheng, Lianmin and Cai, Ruisi and Song, Zhao and Tian, Yuandong and R{\'e}, Christopher and Barrett, Clark and Wang, Zhangyang and Chen, Beidi},
  title     = {{H2O}: Heavy-Hitter Oracle for Efficient Generative Inference of Large Language Models},
  booktitle = {Proc. Adv. Neural Inf. Process. Syst. (NeurIPS)},
  volume    = {36},
  year      = {2023},
  pages     = {34661--34710}
}

@inproceedings{snapkv,
  author    = {Li, Yuhong and Huang, Yingbing and Yang, Bowen and Venkitesh, Bharat and Locatelli, Acyr and Ye, Hanchen and Cai, Tianle and Lewis, Patrick and Chen, Deming},
  title     = {{SnapKV}: {LLM} Knows What You are Looking for Before Generation},
  booktitle = {Proc. Adv. Neural Inf. Process. Syst. (NeurIPS)},
  volume    = {37},
  month     = dec,
  year      = {2024},
  pages     = {22947--22970}
}

@inproceedings{sagekv,
  author    = {Wang, Guangtao and Upasani, Shubhangi and Wu, Chen and Gandhi, Darshan and Li, Jonathan and Hu, Changran and Li, Bo and Thakker, Urmish},
  title     = {{LLMs} Know What to Drop: Self-Attention Guided {KV} Cache Eviction for Efficient Long-Context Inference},
  booktitle = {Proc. Int. Conf. Learn. Representations (ICLR) Workshop Sparsity {LLMs}},
  month     = apr,
  year      = {2025}
}

@article{expected_attn,
  author  = {Devoto, Alessio and Jeblick, Maximilian and J{\'e}gou, Simon},
  title   = {Expected Attention: {KV} Cache Compression by Estimating Attention from Future Queries Distribution},
  journal = {arXiv preprint arXiv:2510.00636},
  month   = oct,
  year    = {2025}
}

@article{caote,
  author  = {Goel, Raghavv and Park, Junyoung and Gagrani, Mukul and Jones, Dalton and Morse, Matthew and Langston, Harper and Lee, Mingu and Lott, Chris},
  title   = {{CAOTE}: {KV} Cache Selection for {LLMs} via Attention Output Error-Based Token Eviction},
  journal = {arXiv preprint arXiv:2504.14051},
  month   = apr,
  year    = {2025}
}

@inproceedings{kivi,
  author    = {Liu, Zirui and Yuan, Jiayi and Jin, Hongye and Zhong, Shaochen and Xu, Zhaozhuo and Braverman, Vladimir and Chen, Beidi and Hu, Xia},
  title     = {{KIVI}: A Tuning-Free Asymmetric 2bit Quantization for {KV} Cache},
  booktitle = {Proc. Int. Conf. Mach. Learn. (ICML)},
  month     = jul,
  year      = {2024},
  pages     = {32332--32344}
}

@inproceedings{kvquant,
  author    = {Hooper, Coleman and Kim, Sehoon and Mohammadzadeh, Hiva and Mahoney, Michael W. and Shao, Yakun Sophia and Keutzer, Kurt and Gholami, Amir},
  title     = {{KVQuant}: Towards 10 Million Context Length {LLM} Inference with {KV} Cache Quantization},
  booktitle = {Proc. Adv. Neural Inf. Process. Syst. (NeurIPS)},
  volume    = {37},
  month     = dec,
  year      = {2024},
  pages     = {1270--1303}
}

@article{gear,
  author  = {Kang, Hao and Zhang, Qingru and Kundu, Souvik and Jeong, Geonhwa and Liu, Zaoxing and Krishna, Tushar and Zhao, Tuo},
  title   = {{GEAR}: An Efficient {KV} Cache Compression Recipe for Near-Lossless Generative Inference of {LLM}},
  journal = {arXiv preprint arXiv:2403.05527},
  month   = mar,
  year    = {2024}
}

@inproceedings{cachegen,
  author    = {Liu, Yuhan and Li, Hanchen and Cheng, Yihua and Ray, Siddhant and Huang, Yuyang and Zhang, Qizheng and Du, Kuntai and Yao, Jiayi and Lu, Shan and Ananthanarayanan, Ganesh and Maire, Michael and Hoffmann, Henry and Holtzman, Ari and Jiang, Junchen},
  title     = {{CacheGen}: {KV} Cache Compression and Streaming for Fast Large Language Model Serving},
  booktitle = {Proc. ACM Conf. SIGCOMM},
  month     = aug,
  year      = {2024},
  pages     = {38--56}
}

@article{lmcache,
  author  = {Liu, Yuhan and Cheng, Yihua and Yao, Jiayi and An, Yuwei and Chen, Xiaokun and Feng, Shaoting and Huang, Yuyang and Shen, Samuel and Zhang, Rui and Du, Kuntai and Jiang, Junchen},
  title   = {{LMCache}: An Efficient {KV} Cache Layer for Enterprise-Scale {LLM} Inference},
  journal = {arXiv preprint arXiv:2510.09665},
  month   = oct,
  year    = {2025}
}

@article{banaserve,
  author  = {He, Yiyuan and Xu, Minxian and Wu, Jingfeng and Hu, Jianmin and Ma, Chong and Shen, Min and Chen, Le and Xu, Chengzhong and Qu, Lin and Ye, Kejiang},
  title   = {{BanaServe}: Unified {KV} Cache and Dynamic Module Migration for Balancing Disaggregated {LLM} Serving in {AI} Infrastructure},
  journal = {Softw. Pract. Exp.},
  volume  = {56},
  number  = {4},
  pages   = {424--444},
  month   = apr,
  year    = {2026}
}

@inproceedings{impress,
  author    = {Chen, Weijian and He, Shuibing and Qu, Haoyang and Zhang, Ruidong and Yang, Siling and Chen, Ping and Zheng, Yi and Huai, Baoxing and Chen, Gang},
  title     = {{IMPRESS}: An Importance-Informed Multi-Tier Prefix {KV} Storage System for Large Language Model Inference},
  booktitle = {Proc. USENIX Conf. File Storage Technol. (FAST)},
  month     = feb,
  year      = {2025},
  pages     = {187--201}
}

@article{Liang21,
  author  = {Liang, Zezu and Liu, Yuan and Lok, Tat-Ming and Huang, Kaibin},
  title   = {Multi-Cell Mobile Edge Computing: Joint Service Migration and Resource Allocation},
  journal = twireless,
  volume  = {20},
  number  = {9},
  pages   = {5898--5912},
  month   = sep,
  year    = {2021}
}

@article{Guo23,
  author  = {Guo, Fengxian and Peng, Mugen},
  title   = {Efficient Mobility Management in Mobile Edge Computing Networks: Joint Handover and Service Migration},
  journal = {IEEE Internet Things J.},
  volume  = {10},
  number  = {20},
  pages   = {18237--18247},
  month   = oct,
  year    = {2023}
}

@article{dritsas2026resource,
  author  = {Dritsas, Elias and Trigka, Maria},
  title   = {Resource-Aware Deep Reinforcement Learning for Joint Caching and Service Placement in Multi-Access Edge Computing},
  journal = {Electronics},
  volume  = {15},
  number  = {10},
  month   = may,
  year    = {2026},
  note    = {{Art. no.} 2074}
}

@inproceedings{leviathan2023,
  author    = {Leviathan, Yaniv and Kalman, Matan and Matias, Yossi},
  title     = {Fast Inference from Transformers via Speculative Decoding},
  booktitle = {Proc. Int. Conf. Mach. Learn. (ICML)},
  month     = jul,
  year      = {2023},
  pages     = {19274--19286}
}

@inproceedings{vaswani,
  author    = {Vaswani, Ashish and Shazeer, Noam and Parmar, Niki and Uszkoreit, Jakob and Jones, Llion and Gomez, Aidan N. and Kaiser, {\L}ukasz and Polosukhin, Illia},
  title     = {Attention is All You Need},
  booktitle = {Proc. Adv. Neural Inf. Process. Syst. (NIPS)},
  volume    = {30},
  month     = dec,
  year      = {2017},
  pages     = {5998--6008}
}

@article{llama3,
  author  = {Grattafiori, Aaron and others},
  title   = {The {Llama} 3 Herd of Models},
  journal = {arXiv preprint arXiv:2407.21783},
  month   = jul,
  year    = {2024}
}

@inproceedings{retrievalhead,
  author    = {Wu, Wenhao and Wang, Yizhong and Xiao, Guangxuan and Peng, Hao and Fu, Yao},
  title     = {Retrieval Head Mechanistically Explains Long-Context Factuality},
  booktitle = {Proc. Int. Conf. Learn. Representations (ICLR)},
  year      = {2025}
}

@inproceedings{llmlingua,
  author    = {Jiang, Huiqiang and Wu, Qianhui and Lin, Chin-Yew and Yang, Yuqing and Qiu, Lili},
  title     = {{LLMLingua}: Compressing Prompts for Accelerated Inference of Large Language Models},
  booktitle = {Proc. Conf. Empirical Methods Natural Lang. Process. (EMNLP)},
  month     = dec,
  year      = {2023},
  pages     = {13358--13376}
}

@inproceedings{selectivecontext,
  author    = {Li, Yucheng and Dong, Bo and Guerin, Frank and Lin, Chenghua},
  title     = {Compressing Context to Enhance Inference Efficiency of Large Language Models},
  booktitle = {Proc. Conf. Empirical Methods Natural Lang. Process. (EMNLP)},
  month     = dec,
  year      = {2023},
  pages     = {6342--6353}
}

@inproceedings{sparse_frontier,
  author    = {Nawrot, Piotr and Li, Jianing and Huang, Renjie and Ruder, Sebastian and Marchisio, Kelly and Ponti, Edoardo},
  title     = {The Sparse Frontier: Sparse Attention Trade-offs in Transformer {LLMs}},
  booktitle = {Findings Assoc. Comput. Linguistics (ACL)},
  month     = jul,
  year      = {2026},
  pages     = {38667--38701}
}

@article{powerlaw_sifting,
  author  = {Koley, Nirav and Singhania, Prajwal and Bhatele, Abhinav},
  title   = {Power Law Guided Dynamic Sifting for Efficient Attention},
  journal = {arXiv preprint arXiv:2506.05300},
  month   = jun,
  year    = {2025}
}

@inproceedings{longbench,
  author    = {Bai, Yushi and Lv, Xin and Zhang, Jiajie and Lyu, Hongchang and Tang, Jiankai and Huang, Zhidian and Du, Zhengxiao and Liu, Xiao and Zeng, Aohan and Hou, Lei and Dong, Yuxiao and Tang, Jie and Li, Juanzi},
  title     = {{LongBench}: A Bilingual, Multitask Benchmark for Long Context Understanding},
  booktitle = {Proc. Annu. Meeting Assoc. Comput. Linguistics (ACL)},
  month     = aug,
  year      = {2024},
  pages     = {3119--3137}
}

@article{mqa,
  author  = {Shazeer, Noam},
  title   = {Fast Transformer Decoding: One Write-Head is All You Need},
  journal = {arXiv preprint arXiv:1911.02150},
  month   = nov,
  year    = {2019}
}

@inproceedings{pyramidkv,
  author    = {Cai, Zefan and Zhang, Yichi and Gao, Bofei and Liu, Yuliang and Li, Yucheng and Liu, Tianyu and Lu, Keming and Xiong, Wayne and Dong, Yue and Hu, Junjie and Xiao, Wen},
  title     = {{PyramidKV}: Dynamic {KV} Cache Compression Based on Pyramidal Information Funneling},
  booktitle = {Proc. Conf. Lang. Model. (COLM)},
  year      = {2025}
}

@inproceedings{distserve,
  author    = {Zhong, Yinmin and Liu, Shengyu and Chen, Junda and Hu, Jianbo and Zhu, Yibo and Liu, Xuanzhe and Jin, Xin and Zhang, Hao},
  title     = {{DistServe}: Disaggregating Prefill and Decoding for Goodput-optimized Large Language Model Serving},
  booktitle = {Proc. USENIX Symp. Operating Syst. Design Implement. (OSDI)},
  pages     = {193--210},
  year      = {2024}
}

@inproceedings{sarathiserve,
  author    = {Agrawal, Amey and Kedia, Nitin and Panwar, Ashish and Mohan, Jayashree and Kwatra, Nipun and Gulavani, Bhargav S. and Tumanov, Alexey and Ramjee, Ramachandran},
  title     = {Taming Throughput-Latency Tradeoff in {LLM} Inference with {Sarathi-Serve}},
  booktitle = {Proc. USENIX Symp. Operating Syst. Design Implement. (OSDI)},
  pages     = {117--134},
  year      = {2024}
}
\end{document}